\documentclass[twocolumn]{journal}

\usepackage{arxiv}

\usepackage[utf8]{inputenc} 
\usepackage[T1]{fontenc}    
\usepackage{amssymb}
\usepackage{amsmath}
\usepackage{hyperref}
\usepackage{tikz}
\usetikzlibrary{positioning,arrows.meta}
\usepackage{lineno}

\usepackage{booktabs}

\usepackage{acronym} 
\usepackage{xcolor}
\usepackage{float}
\usepackage[nolist]{glossaries}
\usepackage{graphicx}
\usepackage{multirow} 
\usepackage{tabularx}  
\usepackage{float}
\usepackage{eurosym}
\usepackage{longtable}
\usepackage{pdflscape} 
\usepackage{subcaption}

\makeglossaries

\title{Economic Impact of Load Forecast Errors on MPC-Based Industrial Energy Management under Peak-Demand Tariffs}

\author{
	Lukas Baur\textsuperscript{1, *}\\
	Fraunhofer Institute for Manufacturing Engineering and Automation (IPA),\\
	Nobelstr. 12, 70569 Stuttgart, Germany\\
	Institute for Energy Efficiency in Production (EEP), University of Stuttgart,\\
	Nobelstr. 12, 70569 Stuttgart, Germany\\
	\texttt{lukas.baur@ipa.fraunhofer.de} \\
	\And
	Amine Aamoume\textsuperscript{1}\\
	Institute of Sustainable Energy Systems (INES), Offenburg University of Applied Sciences,\\
	Badstr. 24, 77652 Offenburg, Germany\\
	\And
	Alexander Sauer\\
	Fraunhofer Institute for Manufacturing Engineering and Automation (IPA),\\
	Nobelstr. 12, 70569 Stuttgart, Germany\\
	Institute for Energy Efficiency in Production (EEP), University of Stuttgart,\\
	Nobelstr. 12, 70569 Stuttgart, Germany\\
	\And
	Michael Schmidt\\
	Institute of Sustainable Energy Systems (INES), Offenburg University of Applied Sciences,\\
	Badstr. 24, 77652 Offenburg, Germany\\
}

\begin{document}
	
	\twocolumn[
	\begin{@twocolumnfalse}
		\maketitle
		\textsuperscript{1} Authors contributed equally to this work and share first authorship.\\
		\textsuperscript{*} Corresponding author: \texttt{lukas.baur@ipa.fraunhofer.de}\\
		
		\begin{abstract}
			Model predictive control (MPC) is increasingly applied in industrial energy management to exploit flexibility under electricity tariffs with peak-demand charges. Since MPC relies on load forecasts, forecast errors can affect control decisions and economic performance. This paper investigates how forecast inaccuracies translate into operating cost penalties in an industrial MPC application from the wood-processing sector.
			
			Both synthetic noise-based forecasts and 10 machine-learning forecasting models are evaluated. Results show that forecast errors can increase the monthly operating cost of the flexible device by approximately 30.3–41.3\,\% under fixed electricity prices and 26.6–40.8\,\% under dynamic pricing compared to the perfect-forecast benchmark. The relationship between forecast accuracy and economic performance exhibits a clear saturation effect. Furthermore, classical statistical error metrics only partially explain MPC performance, as forecasting methods with similar accuracy can lead to noticeably different cost outcomes.
			
			These findings highlight that forecasting methods for MPC-based energy management should be evaluated not only by statistical accuracy but also by their economic impact on control performance.
		\end{abstract}
		
		\vspace{1cm}
	\end{@twocolumnfalse}
	]



\section{Introduction}
\label{sec:introduction}

Industrial energy flexibility denotes the ability of companies to adapt electricity consumption without affecting core processes. At the system level, flexibility supports the integration of variable renewable generation and compensates for the reduction of dispatchable capacity \cite{PAPAEFTHYMIOU20181026}. At the company level, flexibility enables cost reduction through time-varying energy prices and peak demand charges.

The technical potential for industrial flexibility is substantial. In Germany, industry accounts for approximately 44\% of total electricity consumption \cite{Lund2015}. A report by the \textit{Umweltbundesamt} \cite{Bailey2015} estimates a technical demand response potential of 6.5~GW for at least one hour. Under current regulatory and technical constraints, about 3.5~GW are considered economically viable \cite{JanStede2016}. Realizing this potential requires not only technical adjustability but also control strategies capable of forecasting, scheduling, and optimizing energy use under operational and economic constraints.

\acf{MPC} provides a suitable framework for this task \cite{schwenzer2021review}. It determines control actions over a receding horizon based on forecasts of relevant variables while respecting system constraints. In industrial applications, electricity tariffs often include peak demand components in addition to energy-based charges. Under such tariff structures, control decisions depend on anticipated load levels. Forecast errors can alter peak formation and affect billing-period costs. Since peak demand charges are determined by the maximum realized load within a billing period, deviations between forecasted and realized load may lead to persistent cost effects.

This motivates the investigation of how forecast errors influence the economic performance of industrial MPC under peak demand tariff structures.

While load forecasting and \ac{MPC} have been widely studied \cite{hong2016probabilistic,oldewurtel2012use}, the sensitivity of industrial MPC-based energy management to forecast errors remains insufficiently quantified. Existing work primarily addresses residential systems or microgrids \cite{parisio2014model}, or evaluates forecast quality using statistical metrics such as RMSE or MAE \cite{yildiz2017review}. These metrics do not directly capture the economic impact of forecast errors under tariff structures with peak demand charges.

This paper therefore investigates how forecast errors of uncontrollable base loads translate into economic performance in an industrial MPC setting with peak demand tariffs. A real case study from the wood-processing sector is analyzed. Ten  state-of-the-art machine-learning forecasting models are evaluated based on their impact on MPC performance rather than solely on statistical error metrics.

The main contributions of this work are threefold. First, the sensitivity of MPC-based industrial energy management to load forecasting errors is quantified using a real-world industrial application. Second, both synthetic forecast-error scenarios and machine-learning-based forecasts are investigated, enabling a systematic comparison between forecast quality and control performance. Third, the study analyzes the relationship between statistical forecasting metrics and economic MPC outcomes, revealing that forecast accuracy alone is not sufficient to explain operational performance under peak-demand tariff structures.

The remainder of this paper is structured as follows. 
Section~\ref{sec:related_work} reviews existing work on MPC-based industrial energy management and the role of forecasting and forecast errors. 
Section~\ref{sec:methods} presents the methodological framework, including the industrial use case, the MPC formulation, the generation of ML and synthetic forecasts. Section~\ref{sec:results} analyzes and discusses how forecast errors affect the operation of the flexible chopper system under peak-demand tariffs, and interprets these findings with respect to classical forecasting accuracy metrics and economic MPC performance. 
Finally, Section~\ref{sec:conclusion} summarizes the main insights and outlines directions for future research.

\section{Related Work}
\label{sec:related_work}
\subsection{Model Predictive Control for Energy Management}
Model predictive control (MPC) has a long tradition in industrial process control, particularly in chemical and manufacturing industries, where it is used to optimize throughput, product quality, and process stability under operational constraints \cite{rawlings2009model}. More recently, energy-related and economic objectives have been incorporated into industrial MPC applications, including energy efficiency improvements and cost-oriented operation in energy-intensive sectors \cite{na_optimization_2022, zhang_2023}.

In parallel to its industrial use, MPC has become a standard approach in building energy systems, microgrids, and demand response applications. It is used to schedule flexible loads, coordinate distributed generation, and manage storage under time-varying electricity prices and forecasted weather or renewable generation  \cite{Oldewurtel6573317, MAASOUMY2014377,LI2024113913,dongol_mpc_2019,mier_model-predictive_2022,sawant_demonstration_2021}.
Comprehensive reviews of MPC in building energy systems and microgrids are provided in \cite{serale2018mpc,drgona2020all,ahmad2023review}.

Beyond these applications, MPC has increasingly been applied to exploit the energy flexibility of industrial processes, i.e., their ability to shift or adapt electricity consumption in response to external signals. A structured modeling framework for such flexibility has been proposed in \cite{khatri_active_2021}. MPC-based scheduling is used to achieve cost reduction and peak demand mitigation under time-varying tariffs. Applications span sectors including automotive manufacturing, heavy industry, cold supply chains, and wastewater treatment, where load shifting is coordinated while respecting process and quality constraints \cite{viscito2025physical,zanoli2023multi,satue2025economic}.

\clearpage
\onecolumn
\begin{landscape}
\begin{scriptsize}
\setlength{\tabcolsep}{4pt}
\begin{longtable}{>{\centering\arraybackslash}p{1.2cm} >{\raggedright\arraybackslash}p{1.5cm} >{\raggedright\arraybackslash}p{1.8cm} >{\raggedright\arraybackslash}p{1.8cm} >{\raggedright\arraybackslash}p{1.8cm} >{\raggedright\arraybackslash}p{1.8cm} >{\raggedright\arraybackslash}p{1.8cm} >{\raggedright\arraybackslash}p{1.8cm} >{\raggedright\arraybackslash}p{1.8cm} >{\raggedright\arraybackslash}p{1.5cm} >{\raggedright\arraybackslash}p{2.5cm}}
\caption{Literature overview}\label{tab:literature_overview} \\
\toprule
 & & \multicolumn{3}{l}{\textbf{Use Case}} & \multicolumn{3}{l}{\textbf{Methods}} & \multicolumn{3}{l}{\textbf{Evaluation}} \\
\cmidrule(lr){3-5} \cmidrule(lr){6-8} \cmidrule(lr){9-11}
\textbf{Sector} & \textbf{Source} & \textbf{Type of Flexibility} & \textbf{Facility Type} & \textbf{Control Objective} & \textbf{Use Case Realism} & \textbf{Type of Control} & \textbf{Forecasted Variable} & \textbf{Forecast Methods} & \textbf{Error Metrics} & \textbf{Impact on Control} \\
\midrule
\endfirsthead

\toprule
 & & \multicolumn{3}{l}{\textbf{Use Case}} & \multicolumn{3}{l}{\textbf{Methods}} & \multicolumn{3}{l}{\textbf{Evaluation}} \\
\cmidrule(lr){3-5} \cmidrule(lr){6-8} \cmidrule(lr){9-11}
\textbf{Sector} & \textbf{Source} & \textbf{Type of Flexibility} & \textbf{Facility Type} & \textbf{Control Objective} & \textbf{Use Case Realism} & \textbf{Type of Control} & \textbf{Forecasted Variable} & \textbf{Forecast Methods} & \textbf{Error Metrics} & \textbf{Impact on Control} \\
\midrule
\endhead

\midrule
\multicolumn{11}{r}{\emph{continued on next page}} \\
\bottomrule
\endfoot

\bottomrule
\endlastfoot

\multirow{4}{*}{\rotatebox[origin=c]{90}{\textbf{Industry}}} & Zhang et al. (2016) \cite{Zhang7741228} & Industrial Crushers \& Battery & Cement Plant & Fast Regulation & High (Industrial case study) & MPC \& ARMA & Regulation Signal & ARMA & Tracking error & 1-min forecast adequate; battery buffers residual error\\ \\
\midrule

\multirow{30}{*}{\rotatebox[origin=c]{90}{\textbf{Building \& Microgrid}}} 
 & Oldewurtel et al. (2013) \cite{Oldewurtel6573317} & HVAC Load & Office Building & Comfort \& Energy & High (Field-validated sim) & Stochastic MPC & Weather & Scenario-based SMPC & Energy, Comfort & SMPC saved 5--15\% energy vs. DMPC \\
\cmidrule{2-11}
 & Maasoumy et al. (2014) \cite{MAASOUMY2014377} & HVAC Thermal-Mass & Commercial Building & Energy \& Comfort & Low (Simulation) & Adaptive Robust MPC & Weather \& Internal Gains & Deterministic vs. Worst-case & Energy, Comfort-ratio & RMPC best at 30--67\% error; DMPC best $<$30\% \\
\cmidrule{2-11}
 & Li et al. (2024) \cite{LI2024113913} & Battery Storage & Building \& Microgrid & Storage Optimization & Medium (Historic load) & Classical MPC & Building Load & ANN vs. Persistence & RMSE, Cost & Up to 17\% cost rise as RMSE grows \\
 \cmidrule{2-11}
& Langtry et al. (2024) \cite{LANGTRY2024114605} & District Battery \& Loads & Multi-Building Campus & Cost \& PV Curtailment & Medium (Multi-year data) & Classical MPC & Aggregated Load & MLP, LSTM, Baseline & MAE, RMSE, Cost & 10\% higher forecast error noticeably increases cost \\
\cmidrule{2-11}
 & Huang et al. (2021) \cite{HUANG2021116027} & HVAC \& Storage & Office Building & Cost Reduction & Low (Simulation) & Classical MPC & Internal \& Ambient Vars & Varying Discretization & Prediction error, Cost, CPU & Poorer forecasts raised cost; 5-min steps cut CPU 96\% \\
\cmidrule{2-11}
 & Langner et al. (2024) \cite{LANGNER2024113753} & PV, Battery \& Loads & Residential Smart Home & Cost \& Comfort & High (Real data) & Det., Robust \& Stoch. MPC & Weather, Solar, Plug-loads & Worst-case bounds, Gaussian & Comfort-violations, Cost & RMPC +4.5\% cost; SMPC $<$1\% cost at high error \\
\cmidrule{2-11}
 & Manzolini et al. (2024) \cite{forecast6030032} & EV, PV \& BESS & Microgrid & Cost Reduction & High (Validated microgrid) & Rolling-horizon MILP & PV Output, EV Demand & LSTM, Persistence, Hybrid ANN & RMSE, Cost delta & Combined error increased cost by 10\% \\
\cmidrule{2-11}
 & Schreck et al. (2020) \cite{schreck2020methodological} & Battery Storage & Residential \& Microgrid (LEM) & Cost Reduction & Medium (Simulation) & Math. Optimization & Load & Synthetic & MAPE & 70\% to 20\% MAPE reduction increases participant benefit from -6 to 3 ct/kWh \\
\midrule

\multirow{7}{*}{\rotatebox[origin=c]{90}{\begin{tabular}{@{}c@{}}\textbf{Distribution \&} \\ \textbf{Transmission} \\ \textbf{Grid}\end{tabular}}} & Ranaweera et al. (1997) \cite{ranaweera1997economic} & System Reserve & Grid (Dist. / Trans.) & Unit Commitment & Low (Simulation) & Math. Optimization & Load & Synthetic & Relative error & Impact decreases linearly between 15\% and 5\% error \\
\cmidrule{2-11}
 & Ortega-Vazquez et al. (2006) \cite{ortega2006economic} & Spinning Reserve & Grid (Transmission) & Unit Commitment & High (Real network data) & Math. Optimization & Load & Synthetic & Relative error & Daily cost increase of \$590 (1\% error) to \$3763 (5\% error) \\

\end{longtable}
\end{scriptsize}
\end{landscape}
\clearpage
\twocolumn

\subsection{Forecast Uncertainty and Economic Impact in MPC}

A growing body of work investigates how forecast inaccuracies propagate into control decisions and economic outcomes. Table~\ref{tab:literature_overview} summarizes representative studies across different application domains, indicating the type of flexibility considered, the nature of forecast errors, and their documented impacts.

Despite this evidence, most existing studies focus on residential, building, microgrid, or power system contexts rather than industrial processes. Moreover, only few works explicitly examine how load forecast errors affect MPC-based exploitation of industrial energy flexibility, particularly under tariff structures that include peak demand \cite{alasali2017optimal}. As indicated in Table~\ref{tab:literature_overview}, systematic analyses in this domain remain limited.

\subsection{Load Forecasting in the Industrial Sector}
Given the demonstrated sensitivity of MPC performance to forecast accuracy, understanding the characteristics and methods of industrial load forecasting is essential. 
In modern industrial environments, load forecasting plays a central role in numerous downstream tasks. Scheduling of controllable loads and generators, as well as demand response measures, typically relies on accurate load forecasts~\cite{bracale2017short}. 
This enables optimization objectives such as peak-load reduction, participation in energy control reserve markets, and systematic optimization of energy procurement~\cite{kumar2022machine, ungureanu2019industrial, yan2025review}.
In some countries, providing load forecasts is even mandatory for electricity procurement~\cite{wang2020short}. 
Beyond operational planning, load forecasts can also support energy anomaly detection by identifying contextual deviations in consumption patterns~\cite{theumer2021anomaly}.

The forecasting of industrial loads poses a challenge in many respects.
First, individual consumers are significantly more difficult to predict in general, since their behavior is more volatile than that of an aggregated community \cite{wang2020short} due to the portfolio effect. 
More concretely, forecasts of industrial loads exhibit relative error rates up to five times higher than those of aggregated system loads, and 1.5 times higher than commercial loads~\cite{11341138}. 
Moreover, industrial loads show a wide range of complex daily and weekly behavioral patterns \cite{bracale2017short}, which can change rapidly depending on order volumes, operational schedules, and shift planning.
In contrast, aggregated loads are more strongly influenced by broader factors such as weather conditions and holiday periods, and are therefore easier to forecast \cite{bracale2017short}.
Lastly, there is comparatively little literature specifically on industrial forecasting available~\cite{bracale2017short}, likely due to the lack of publicly available industrial load datasets~\cite{baur2024datasets}. The latter also makes it difficult to compare new approaches, models, and architectures within identical experimental setups.

The literature distinguishes between four types of load forecasting based on the forecast horizon: very-short-term (up to 1 hour), short-term (up to weeks), medium-term (up to a year), and long-term forecasts~\cite{azeem2021electrical}, while most of the literature concentrates on short-term forecasting (STLF) due to its connection to the power system (market trading, billing)~\cite{kondaiah2022review}.
Similar to general time-series forecasting, electric load forecasting encompasses a wide range of approaches and methodologies in the literature. 
The spectrum includes similar-day approaches, regression models, exponential smoothing, stochastic time series, artificial (recurrent) neural networks, expert systems, fuzzy logic, kernel-based methods such as support vector machines, and other \acf{ML} approaches such as (boosted) decision trees ~\cite{azeem2021electrical,wang2020short,alfares2002electric}.

Regarding modeling architectures, hierarchical forecasts (multi-time series approaches)~\cite{yang2022hierarchical, song2024multi} for the consistent forecasting of hierarchical time series -- such as energy meters at the overall, hall, and machine levels -- and probabilistic forecasts~\cite{xu2022probabilistic, wang2022novel} are currently the focus of research.

\section{Case Study Design and Methodology}
\label{sec:methods}

This section introduces the industrial case study and outlines the methodological framework used for the analysis. It covers the system description, the MPC formulation, data and parameterization, forecast generation, and the simulation and evaluation procedure.

\subsection{Industrial Use Case} 
\label{sec:use_case}

The study considers a real-world small-to-medium-sized furniture manufacturer in Germany. Peak electrical demand reaches up to 0.55~MW.  Heat for space heating and process demand (notably paint drying) is supplied by a biomass system that combusts wood chips produced from on-site wood waste.

\begin{figure}[H]
\centering
\includegraphics[width=1.0\linewidth]{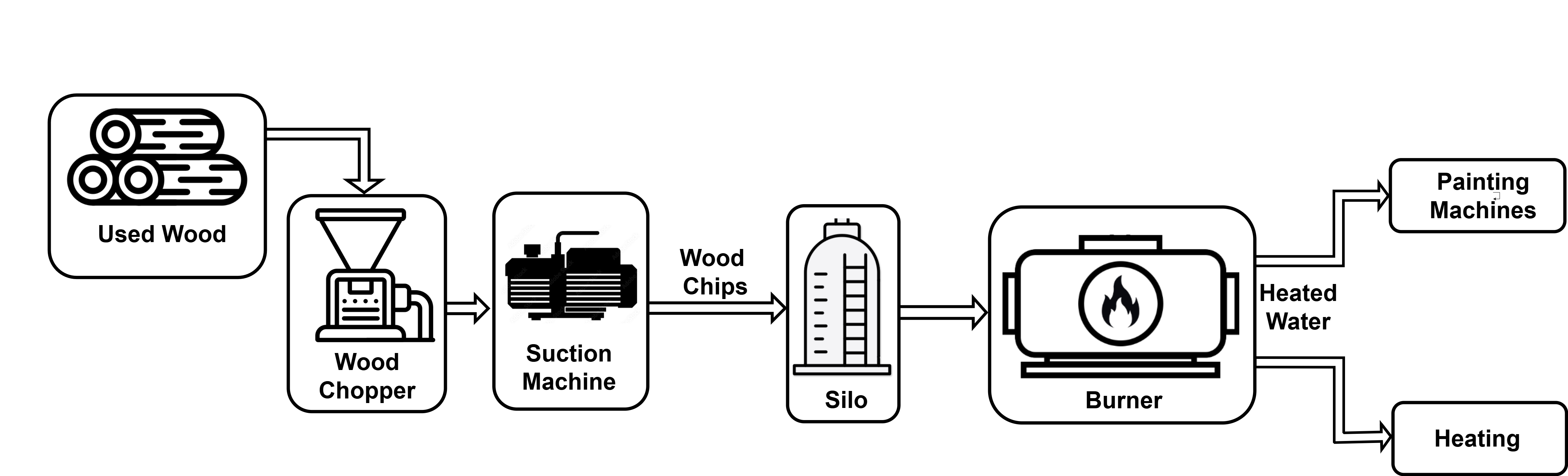}
\caption{Industrial heating process based on wood waste. Flexibility arises in the chopper--silo--burner subsystem}
\label{fig:hiller_process}
\end{figure}

Flexibility arises in the chopper--silo--burner subsystem (Figure~\ref{fig:hiller_process}). A chopper produces wood chips at a fixed electrical power of $P_{\text{ch}}=150$~kW when operated. Produced chips are stored in a silo and later consumed by the burner at a rate determined by thermal demand. For modeling, chip production is assumed proportional to the electrical energy consumed by the chopper.

The objective is to minimize electricity costs while ensuring reliable chip supply. Constraints include: (i) demand-driven chip consumption must be met, (ii) silo inventory must remain within limits, (iii) an end-of-day inventory target must be satisfied, and (iv) operational restrictions apply (working hours only, no weekends/holidays, and minimum runtime of 30~minutes once started). Optimization is performed once per day to provide an actionable daily schedule for operators.

\subsection{MPC Problem Formulation}
\label{sec:mpc_formulation}

\paragraph{Notation} Daily scheduling is formulated as a mixed-integer linear MPC problem.  For a table of notations, refer to Appendix~\ref{sec:MPC_notation}. 
The sampling time is $\Delta t=0.25$~h. At the beginning of each day $d=1,2,\dots,N_d$, the optimization is solved over $N=192$ steps (48~h), while only the first $N_c=96$ steps (24~h) are implemented. Here, $N_d$ is the number of days in the billing period (typically one month). The notation $(\cdot)_{k|d}$ denotes the value of a variable at step $k$ based on information available at the start of day $d$.

\paragraph{States, inputs, and disturbances}
The system includes the silo inventory \( x_{k|d} \) [m$^3$] as dynamic state variable. The binary control input \( u_{k|d} \in \{0,1\} \) represents the chopper operation, with \( u_{k|d}=1 \) corresponding to operation at the fixed electrical power \( P_{\text{ch}}\).

The MPC uses forecasts of electricity price $\hat{\pi}_{k|d}$ [\euro/kWh], chip consumption $\hat{c}_{k|d}$ [m$^3$ per step], and uncontrollable electrical load $\hat{p}_{k|d}$ [kW] (total load excluding the chopper). This work considers forecast errors only in the uncontrollable load, i.e., $\pi_{k|d}=\hat{\pi}_{k|d}$ and $c_{k|d}=\hat{c}_{k|d}$.

The realized total load $P_{\text{tot},k|d}$ and the predicted total load 
$\hat{P}_{\text{tot},k|d}$ are then given by
\begin{equation}
	\begin{aligned}
P_{\text{tot},k|d} &= p_{k|d} + u_{k|d} P_{\text{ch}}, 
\\
\hat{P}_{\text{tot},k|d} &= \hat{p}_{k|d} + u_{k|d} P_{\text{ch}}.
	\end{aligned}
\label{eq:Ptot}
\end{equation}
Calendar parameters $W_{k|d}\in\{0,1\}$ (weekend/holiday) and $U_{k|d}\in\{0,1\}$ (working hours) restrict operation.

\paragraph{Pricing mechanism}
Electricity costs combine an energy charge and a demand charge. The energy charge is additive over time and depends on the time-varying price signal. The demand charge depends on the maximum realized total load within the billing period. To account for this non-additive structure in daily optimization, an auxiliary variable $\hat{P}^{\max}_d$ represents the anticipated month-to-date peak up to the end of day $d$:
   
\begin{equation}
	\begin{aligned}
\hat P^{\max}_d &\geq \hat P_{\text{tot},k|d}, \; k=0,\dots,N-1, 
\\
\hat P^{\max}_d &\geq P^{\max}_{d-1}.
	\end{aligned}
\label{eq:Pmax}
\end{equation}
Here, $P^{\max}_{d-1}$ is the realized peak observed up to the previous day. The demand charge is billed at $\pi_{\text{peak}}/N_d$ [\euro/kW] per day.

Note that the realized total cost of a billing period can only be determined ex post, once the true monthly peak is known. The daily MPC therefore minimizes a proxy objective consisting of the energy charge and an anticipated demand charge based on the auxiliary peak variable. This allows the non-additive monthly peak charge to be represented 
in a sequential daily optimization problem.

\paragraph{Dynamics and constraints}
The silo inventory is the only physical state variable of the system. 
Its dynamics are modeled as a material balance:
\begin{align}
x_{k+1|d} &= x_{k|d} + r\,u_{k|d} - \hat c_{k|d}, \\
x_{0|d} &= \hat{x}^{\text{meas}}_d, \\
s_{\min} &\le x_{k|d} \le s_{\max}.
\end{align}
Here, $r$ denotes the chip production per time step.
The term $\hat c_{k|d}$ represents the forecast chip consumption, 
and $\hat{x}^{\text{meas}}_d$ is the measured silo inventory at the beginning of day $d$. 
The inventory is constrained between given storage limits 
$s_{\min}$ and $s_{\max}$.
All remaining operational and tariff-related constraints are formulated as linear mixed-integer conditions, including working-hour and calendar restrictions, minimum runtime and startup logic, soft end-of-day inventory targets, and the tracking of the anticipated monthly peak load. For completeness, the full mathematical formulation is provided in Appendix~\ref{app:MPC-formulation}.

\paragraph{Objective}
For each day $d$, the MPC minimizes the anticipated electricity cost over the 48\,h prediction horizon:
\begin{align*}
\min_{\{u_{k|d}\}} \hat J_d =&
\sum_{k=0}^{N-1} \hat{\pi}_{k|d}\,u_{k|d} P_{\text{ch}} \Delta t \\
&+ \pi_{\text{peak}}\frac{2}{N_d}\,\hat P^{\max}_d 
+ (\zeta^-_d + \zeta^+_d).
\end{align*}
The optimization is performed with respect to the control sequence $u_{k|d}$, while the auxiliary peak variable $\hat P^{\max}_d$ is jointly determined through the load relation in~\eqref{eq:Ptot} and the month-to-date peak definition in~\eqref{eq:Pmax}. 
The first term represents the energy cost of the chopper, the second term approximates the monthly demand charge via the anticipated peak, and the last term penalizes deviations from the end-of-day inventory target (see Appendix~\ref{app:MPC-formulation} for details). 
The energy cost of the uncontrollable load is omitted, as it does not affect the optimization.

Importantly, this objective is a proxy for the true billing-period cost
\[
J_{\text{BP}} =
\sum_{d=1}^{N_d} \sum_{k=0}^{N_c-1}
\pi_{k|d}\big(p_{k|d} + u_{k|d} P_{\text{ch}}\big)\Delta t
+ \pi_{\text{peak}} P_{N_d}^{\max},
\]
which depends on the single highest realized peak within the month. 
The daily MPC therefore approximates the non-additive monthly peak charge through the anticipated peak variable $\hat P^{\max}_d$.

\paragraph{Receding horizon policy} At the beginning of each day $d$, the current silo inventory $x_{0|d}$ is measured and the month-to-date peak $P^{\max}_{d-1}$ is updated from realized data. Forecasts
$\{\hat p_{k|d}, \hat \pi_{k|d}, \hat c_{k|d}, W_{k|d}, U_{k|d}\}$ are obtained and the optimization problem is solved. Although two-day-ahead forecasts are available, only the first 24\,h of the optimal control sequence are implemented to align with the real-world application. On the following day, the procedure is repeated with updated measurements and forecasts.

\subsection{Data and Parametrization}
\label{sec:data}

Electricity and thermal demand measurements were obtained from the company’s energy monitoring system and aggregated to 15-minute resolution to match the simulation time step and billing interval.

Electricity prices were taken from the EPEX SPOT day-ahead (DE-LU) market~\cite{epexspot}. To ensure comparability across scenarios, a single representative 15-minute intra-day price profile was applied uniformly to all 214 simulated days (April 1st to October 31st). Monthly billing follows a standard German industry practice: the maximum peak load per calendar month is charged at 13~\euro/kW and resets at month boundaries.

Technical flexibility parameters were provided by the company. The chopper operates at a fixed electrical power of $P_{\text{ch}}=150$~kW. The silo inventory is bounded between $s_{\min}=10$~m$^3$ and $s_{\max}=60$~m$^3$, with a soft end-of-day target band of $40 \le s_{96} \le 55$~m$^3$ on working days. Operation is restricted to weekdays between 05:00 and 17:00, with no production on weekends or public holidays.

\subsection{Load Forecasting}
\label{sec:forecasting_main}
This section addresses the generation of the required forecast inputs. First, the underlying setup is explained, followed by a description of the evaluation metrics applied (Sections~\ref{sec:forecasting_overall_setup} and~\ref{sec:forecasting_metrics}).
To investigate a broad range of effects, two types of forecasts were generated. First, realistic model-based forecasts were produced within the framework of a \ac{ML} benchmark (Section~\ref{sec:forecasting_ml}). Second, synthetic forecasts were created to enable the coverage of a wider spectrum of forecast error characteristics (Section~\ref{sec:forecasting_artificial}).

\subsubsection{Forecast Setup}
\label{sec:forecasting_overall_setup}

\begin{figure}[H]
\centering
\includegraphics[width=0.95\linewidth]{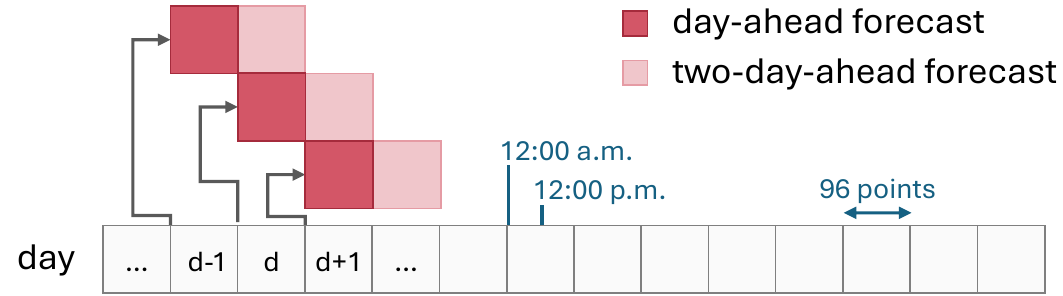}
\caption{Forecast setup: Two-day-ahead multi-step forecast}
\label{fig:forecast_setup}
\end{figure}

An overview of the forecasting setup is depicted in Figure~\ref{fig:forecast_setup}.
The overall goal was to daily generate  time series forecasts two days ahead in a multivariate multi-step forecast setting, i.e., predicting all $2 \times 96$ time points at once. 
The prediction is calculated at the very beginning of the day (0:00).

Accordingly, for each time point, there are two forecasts: the day-ahead prediction calculated on the previous day and the two-day-ahead prediction calculated two days prior. 
To simplify the evaluation, the two time series (day-ahead and two-day-ahead) are separated and analyzed independently of each other.

\subsubsection{Forecast Error Metrics}
\label{sec:forecasting_metrics}

\paragraph{Key Metrics}
To quantify the forecast error, specific error metrics are employed.
While numerous metrics exist for this purpose, this paper focuses on two: the \ac{sMAPE} and the \ac{MAE}. A brief discussion on the rationale behind the choice of these metrics, along with their formal definitions, is provided in Appendix~\ref{sec:appendix_metrics}.

\paragraph{Further metrics}
For completeness, the evaluation also includes \ac{MAPE}, \ac{MSE}, \ac{RMSE}, and \ac{relMAE}, with their performances reported in the results tables. These metrics, however, will not be discussed further.

\subsubsection{ML-based Forecasts}
\label{sec:forecasting_ml}

\paragraph{Preprocessing}
The dataset was divided into training and testing periods to train the models. 
The training period covered 39 months (January 2021 to March 2024), and the testing period spanned seven months (April to October 2024). 
This split was chosen because the time series data for chopper load was only available from April 2024 on. 
Subsequently, the load curves were normalized (Min-Max scaling) and supplemented with additional features.

\paragraph{Features}
A preliminary investigation of autocorrelation revealed daily and weekly self-similarity of the load. 
Therefore, values from the previous week were added as lagged features. For day-ahead prediction and the two-day-ahead prediction, features from the last day's time point were added in addition.
The following temporal features were added as timestamps (converted to local time zone): weekday (one-hot encoded), relative day of the year (periodically normalized), and quarter-hour (categorical). The following weather data were also incorporated: temperature, relative humidity, and precipitation. 
The feature wind speed was excluded after a preliminary analysis due to a lack of correlation.

\paragraph{Models}
Ten models from different model classes were used for the forecast, in addition to two lagged value baselines based on historical data only.
Each class of models is characterized by distinct properties and specific requirements.
A description of the chosen models and the rationale behind their selection are provided in Appendix~\ref{sec:appendix_models}.

\paragraph{Training}
For hyperparameter optimization, grid search combined with $k$-fold cross-validation was selected for our experiments to ensure model generalizability, even with limited data. 
Appendix~\ref{sec:hyperparam_table_sec} provides a detailed listing of the model hyperparameters used during training.
In all experiments, $k=5$ was used, as this is a common choice in the literature~\cite{nti2021performance}. 
This value offers a reasonable balance in evaluating the generalizability of the hyperparameters.
Hyperparameter tuning was only applied on the training set.
The test set was used solely to evaluate the final models. 

\paragraph{Benchmarking and Results}
Tables~\ref{tag:benchmark_results_day_ahead} and \ref{tag:benchmark_results_two_day_ahead} present the results of the model benchmark, evaluated separately for the day-ahead and two-day-ahead forecast horizons. The models are ranked according to their sMAPE performance for the day-ahead forecasts, starting with the best-performing model. The baselines were added as a reference, where applicable.

\begin{figure}[t]
\centering
\includegraphics[width=1.0\linewidth]{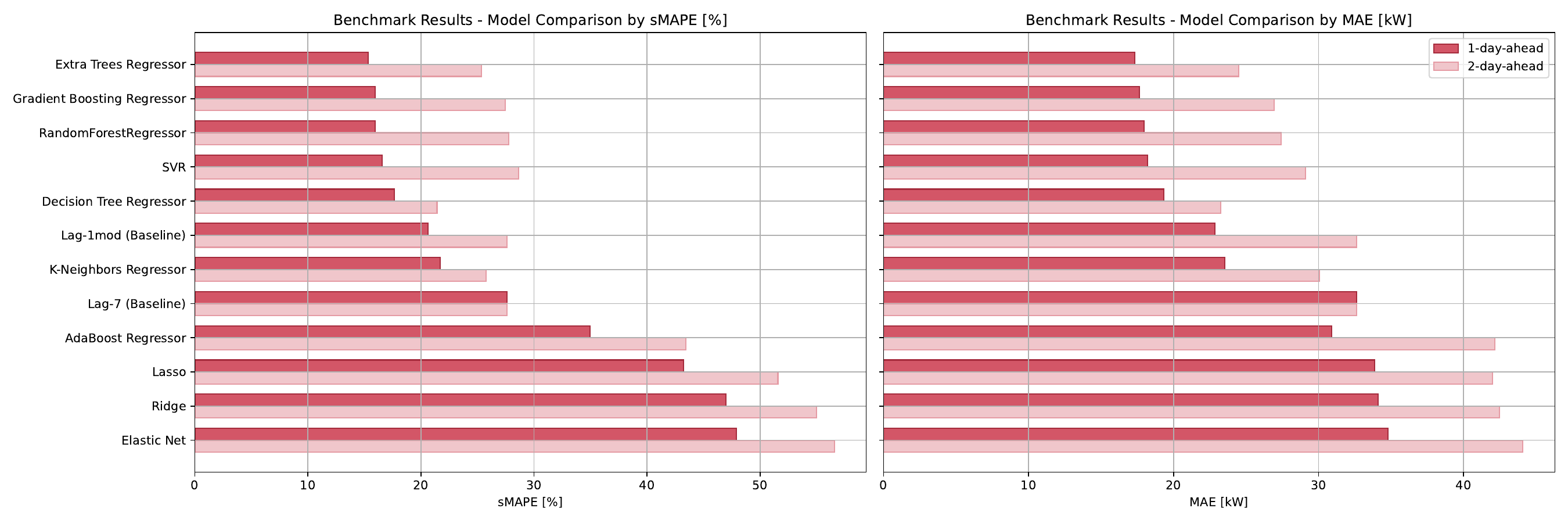}
\caption{Results of the ML-forecast benchmark focusing on the individual model performances. Evaluated for the two key metrics \ac{sMAPE} and \ac{MAE}}
\label{fig:barplot_ml_experiments}
\end{figure}

Figure~\ref{fig:barplot_ml_experiments} provides a graphical representation of the benchmark results, showing the corresponding metric values for each model for both forecast horizons. No single model consistently achieves the best results for both day-ahead and two-day-ahead forecasts. The top three models for day-ahead forecasts are \ac{ETR}, \ac{GBR}, and \ac{RFR}, while for two-day-ahead forecasts, the best-performing models are \ac{DTR}, \ac{ETR}, and \ac{kNNR}. 
The different evaluation metrics provide a largely consistent overall picture and strongly correlate with each other. 
A detailed analysis of these correlations is provided in Appendix~\ref{sec:app_comparison_of_metrics}. 

As expected, forecast accuracy decreases with a longer prediction horizon: the median \ac{sMAPE} for day-ahead forecasts is 21.16\%, whereas for two-day-ahead forecasts it increases to 27.7\%. 
This highlights the increased difficulty of longer-term predictions. A more detailed forecast comparison across the two horizons is provided in Appendix~\ref{sec:appendix_twoday_vs_one_day_ahead}.

\begin{table*}[ht]
\centering
\caption{Day-ahead forecast performances (sorted by \ac{sMAPE}), evaluated on testset}
\resizebox{\textwidth}{!}{%
\begin{tabular}{lrrrrrr}
\toprule
\textbf{Model} & \textbf{sMAPE [\%]} & \textbf{MAE [kW]} & \textbf{MAPE [\%]} & \textbf{MSE [(kW)²]} & \textbf{RMSE [kW]} & \textbf{relMAE [\%]} \\
\hline
\midrule
ExtraTreesRegressor         & \textbf{15.35} & \textbf{17.33} & \textbf{17.70} & \textbf{1050.43} & \textbf{32.41} & \textbf{14.08} \\
GradientBoostingRegressor   & 15.94 & 17.63 & 18.43 & 1093.60 & 33.07 & 14.32 \\
RandomForestRegressor       & 15.97 & 17.95 & 19.12 & 1181.16 & 34.37 & 14.58 \\
SVR                         & 16.56 & 18.22 & 18.33 & 1362.17 & 36.91 & 14.80 \\
DecisionTreeRegressor       & 17.63 & 19.32 & 21.38 & 1389.88 & 37.28 & 15.69 \\
KNeighborsRegressor         & 21.69 & 23.55 & 23.96 & 1917.63 & 43.79 & 19.13 \\
AdaBoostRegressor           & 34.95 & 30.92 & 45.91 & 2589.99 & 50.89 & 25.11 \\
Lasso                       & 43.22 & 33.88 & 61.63 & 3262.53 & 57.12 & 27.52 \\
Ridge                       & 46.97 & 34.10 & 63.53 & 3187.26 & 56.46 & 27.69 \\
ElasticNet                  & 47.91 & 34.80 & 65.70 & 3209.06 & 56.65 & 28.26 \\
\hline
\textbf{Lag-1d (mod) Baseline} & 20.63 & 22.84 & 32.56 & 2762.24 & 52.56 & 18.55 \\
\textbf{Lag-7d Baseline}       & 27.62 & 32.61 & 43.15 & 4742.16 & 68.86 & 26.49 \\
\hline
\bottomrule
\end{tabular}%
\label{tag:benchmark_results_day_ahead}
}
\end{table*}

\begin{table*}[ht]
\centering
\caption{Two-day-ahead forecast performances (sorted by \ac{sMAPE}), evaluated on testset}
\resizebox{\textwidth}{!}{%
\begin{tabular}{lrrrrrr}
\toprule
\textbf{Model} & \textbf{sMAPE [\%]} & \textbf{MAE [kW]} & \textbf{MAPE [\%]} & \textbf{MSE [(kW)²]} & \textbf{RMSE [kW]} & \textbf{relMAE [\%]} \\
\hline
\midrule
DecisionTreeRegressor       & \textbf{21.42} & \textbf{23.25} & \textbf{25.65} & 1934.94 & 43.99 & \textbf{18.88} \\
ExtraTreesRegressor         & 25.35 & 24.50 & 38.91 & \textbf{1786.39} & \textbf{42.27} & 19.90 \\
KNeighborsRegressor         & 25.75 & 30.05 & 41.59 & 3661.97 & 60.51 & 24.40 \\
GradientBoostingRegressor   & 27.44 & 26.95 & 50.54 & 2165.07 & 46.53 & 21.89 \\
RandomForestRegressor       & 27.78 & 27.41 & 49.44 & 2254.03 & 47.48 & 22.26 \\
SVR                         & 28.64 & 29.10 & 47.42 & 2816.83 & 53.07 & 23.64 \\
AdaBoostRegressor           & 43.43 & 42.16 & 86.92 & 4475.79 & 66.90 & 34.24 \\
Lasso                       & 51.58 & 42.00 & 82.31 & 4293.02 & 65.52 & 34.11 \\
Ridge                       & 54.98 & 42.49 & 84.83 & 4281.29 & 65.43 & 34.51 \\
ElasticNet                  & 56.57 & 44.10 & 88.79 & 4468.37 & 66.85 & 35.82 \\
\hline
\textbf{Lag-7d Baseline}       & 27.62 & 32.61 & 43.15 & 4742.16 & 68.86 & 26.49 \\
\bottomrule
\end{tabular}%
\label{tag:benchmark_results_two_day_ahead}
}
\end{table*}

\subsubsection{Scenario-based Forecasts}
\label{sec:forecasting_artificial}

To analyze the influence of forecast errors on \ac{MPC} optimization, the error must be systematically varied.
As the performance of the trained \ac{ML} models from the previous section is fixed and cannot be altered retrospectively, synthetically generated forecast scenarios with predefined error levels are introduced in this section.
For a target error $\epsilon_t \in E$ with respect to a selected evaluation metric (e.g., \ac{MAE} or \ac{sMAPE}), a forecast scenario is generated such that its error matches the specified value.
Here, $E$ is a realistically predefined error range explained in a following section.

There are many different synthetic time series generation methods available~\cite{hobbs1999analysis,Douglas1998,chatterjee2025gan,chatterjee2023synthetic,salazar2023sequential}.
In this work, slot-wise scaled Gaussian noise was added to the actual load profile,  due to its good interpretability and as it produces realistic statistical error residual distributions by design.
Since load variability is not uniform throughout the day -- with lower deviations at night and stronger stochastic influences during daytime -- a time- and weekday-specific standard deviation was applied.

Specifically, for each time slot of the week (96 intervals × 7 weekdays), the standard deviation was computed based on the values from the corresponding time slots on the other days. A residual was then sampled from a normal distribution using this standard deviation and subsequently scaled to match the predefined target error. 

\subsection{Simulation Setup}
\label{sec:simulation_setup}

\begin{figure}[h]
\centering
\includegraphics[width=1.0\linewidth]{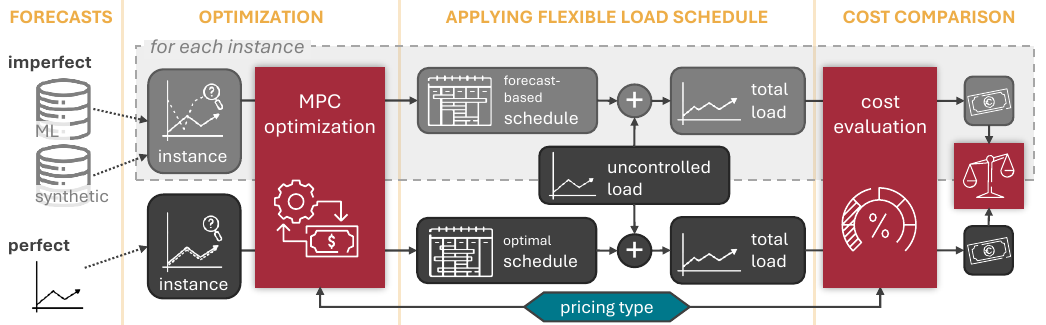}
\caption{Graphical representation of the simulation workflow}
\label{fig:sample_simulation_structure}
\end{figure}

\paragraph{Simulation Workflow}
The general simulation workflow is schematically illustrated in Figure~\ref{fig:sample_simulation_structure}. As a reference case, the \ac{MPC} optimization is performed using a perfect forecast, i.e., $\hat{p}_{k|d}=p_{k|d}$. This yields the optimal flexibility schedule $u^*_{k|d}$ and the resulting total load profile $P^*_{tot,k|d}$, which serves as the benchmark.
For each imperfect forecast (ML-based or synthetic), the \ac{MPC} computes a corresponding flexibility schedule $u_{k|d}$. The resulting total load profile $P_{tot,k|d}$ is then compared with the benchmark $P^*_{tot,k|d}$.

\paragraph{Forecasting Instances Used in the Evaluation}
For the evaluation of the ten \ac{ML}-based forecasting models, only forecasts from the test set were used in order to avoid bias due to potential overfitting on training data. 
The test period comprises 214 days, corresponding to seven billing periods (April 1st to October 31st).
Synthetic (Scenario-based) forecasts were evaluated for the same time period. These forecasts cover a range of forecast errors from 2\% to 40\% \ac{sMAPE} in steps of 2\%. For each of these error levels, 50 independent forecast realizations were considered, resulting in 1,000 forecast scenarios overall. This allows for a statistically meaningful evaluation, as the synthetic forecasts were generated by probabilistically introducing prediction errors.

\paragraph{Pricing Scenarios}
Two different electricity pricing schemes were considered in the simulations in order to assess their robustness with respect to forecast errors.
In the \textit{dynamic-price scenario}, time-varying electricity prices apply to each of the 96 time intervals per day. The optimization, therefore, combines peak-load reduction (demand charge) with shifting consumption to low-price periods.
In the \textit{fixed-price scenario}, the electricity price is constant over time. Consequently, operational costs are determined solely by the total energy consumption, while peak-load reduction remains relevant only through the demand charge.

\paragraph{Cost Evaluation}
For the cost evaluation, only the load shares influenced by the MPC are considered. 
First, the electricity costs are calculated for the resulting total load profiles ($P_{\text{tot},k|d}$ and  benchmark $P^{*}_{\text{tot},k|d}$, respectively). 
Second, the electricity procurement costs of the uncontrollable base load ($p_{k|d}$) are determined.
The cost share attributable to the controllable load is obtained as the difference between these two values. In the following, these costs are referred to as the \emph{chopper operating costs}.


\section{Results and Discussion}
\label{sec:results}

\subsection{Impact of Load Forecast Errors on MPC Cost Performance}

\begin{figure}
    \centering
    \includegraphics[width=1\linewidth]{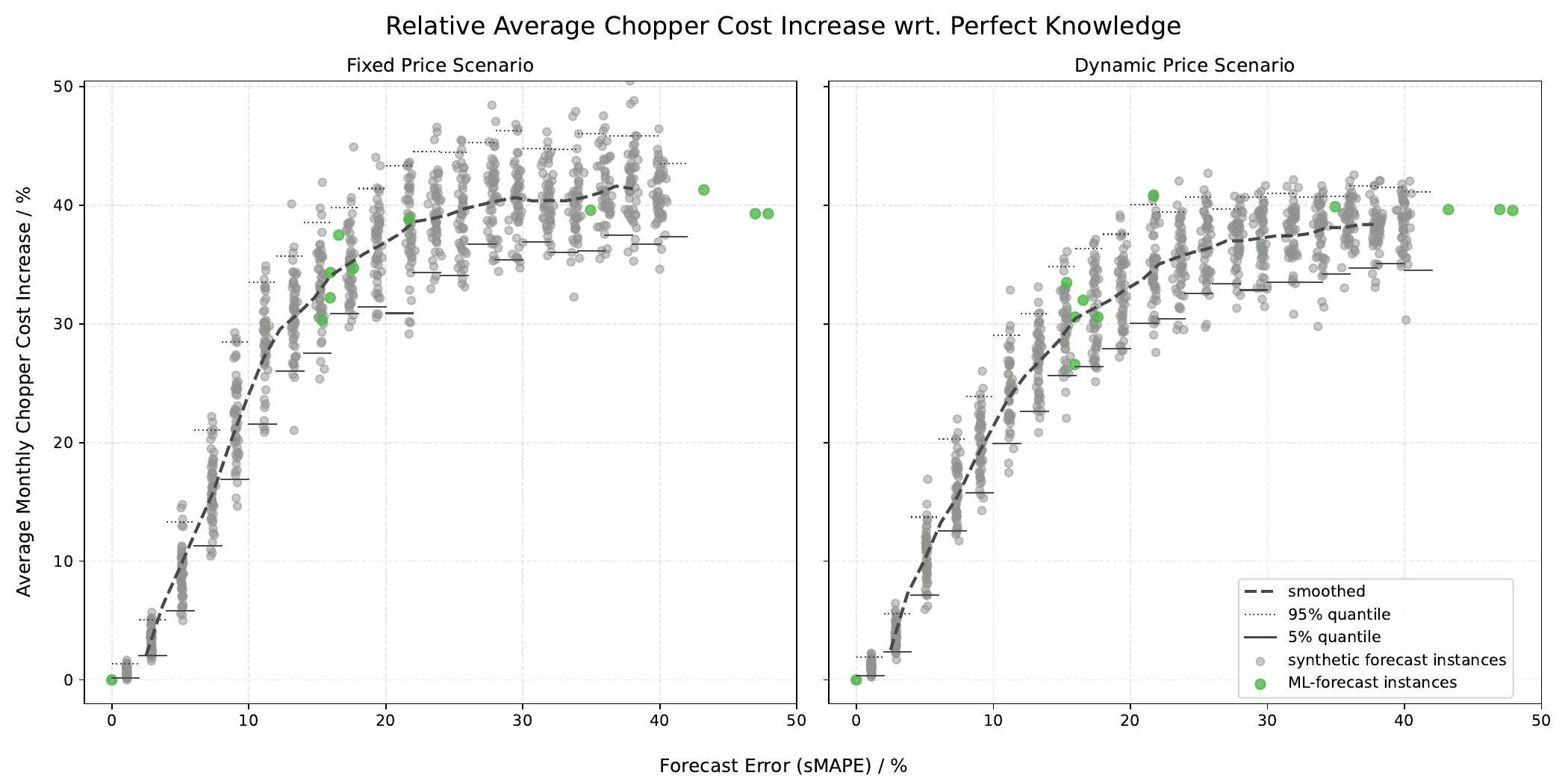}
    \caption{Relative chopper cost increase due to forecast errors with respect to optimization with perfect forecast (left: fixed price scenario, right: dynamic price scenario)
    }
    \label{fig:cost_vs_error_synthetic}
\end{figure}

Figure~\ref{fig:cost_vs_error_synthetic} shows the increase in the average monthly chopper operating cost relative to the perfect-forecast benchmark as a function of the load forecast error (sMAPE), for the fixed-price (left) and dynamic-price (right) scenarios. Each gray dot represents one synthetically generated forecast with a specific noise level, while the green markers correspond to the machine-learning-based forecasts.

In both pricing scenarios, a clear dependence of the realized cost increase on the forecast error can be observed. For small error levels, the cost increase grows rapidly with rising sMAPE, whereas for larger errors a saturation behavior becomes visible. This indicates that already moderate forecast errors can lead to a substantial degradation of MPC performance, while additional errors at higher levels have a reduced marginal impact on costs.

The ML-based forecasts are mainly located in the mid-to-high error range and are associated with cost increases of 30.3--41.3\,\% in the fixed-price case and about 26.6--40.8\,\% under dynamic pricing. This shows that the differences in forecast accuracy obtained by realistic forecasting methods directly translate into economically relevant differences in MPC performance. 

Forecast-induced costs are consistently slightly lower under dynamic pricing than under fixed pricing: the minimum is lower by 3.7 percentage points, the maximum by 0.5 percentage points, and the median by 1.6 percentage points. One possible explanation is that the dynamic-pricing objective combines a load-forecast-sensitive peak-shaving component with a price-driven component.
While peak avoidance strongly depends on the load forecast, the selection of low-price periods remains partly determined by the exogenous price signal and is therefore less affected by load forecast inaccuracies. In addition, small timing deviations may have only a limited economic impact when neighboring time intervals exhibit similar electricity prices. The relative importance of these two components depends on the tariff design and the ratio between energy-related and peak-related charges. Since this study considers only a single tariff parameterization, a systematic sensitivity analysis with respect to tariff structure is left for future work.

These results isolate the impact of load forecast errors under otherwise perfect price forecasts, model knowledge, and ideal control realization, such that the observed cost penalties can be attributed solely to load forecast inaccuracies. In the following subsections, we analyze the underlying mechanisms of this behavior in more detail.

\subsection{Mechanisms of Forecast-Error-Induced Peak Increases}

To better understand the cost effects observed in the previous subsection, we now analyze how individual forecast errors propagate through the rolling-horizon MPC and affect peak formation at the level of single daily optimization problems. Recall that the optimization over the entire billing period is realized by successively solving daily \emph{proxy} MPC problems with a two-day prediction horizon, of which only the first 24~h are implemented. After each day, the realized total load is used to update the peak demand since the beginning of the billing period, which then enters the next daily optimization.

\paragraph{Fixed-price scenario}
In the fixed-price case, the timing of the chopper operation does not affect the energy cost, since the electricity price is constant over time. Consequently, the total energy cost of chopping is mainly determined by the required amount of chips and thus by the heat demand, and is largely independent of the forecast quality. In this case, MPC performance is therefore dominated by the peak-avoidance objective.

\begin{figure}
    \centering

    \begin{subfigure}{\linewidth}
        \centering
        \includegraphics[width=\linewidth]{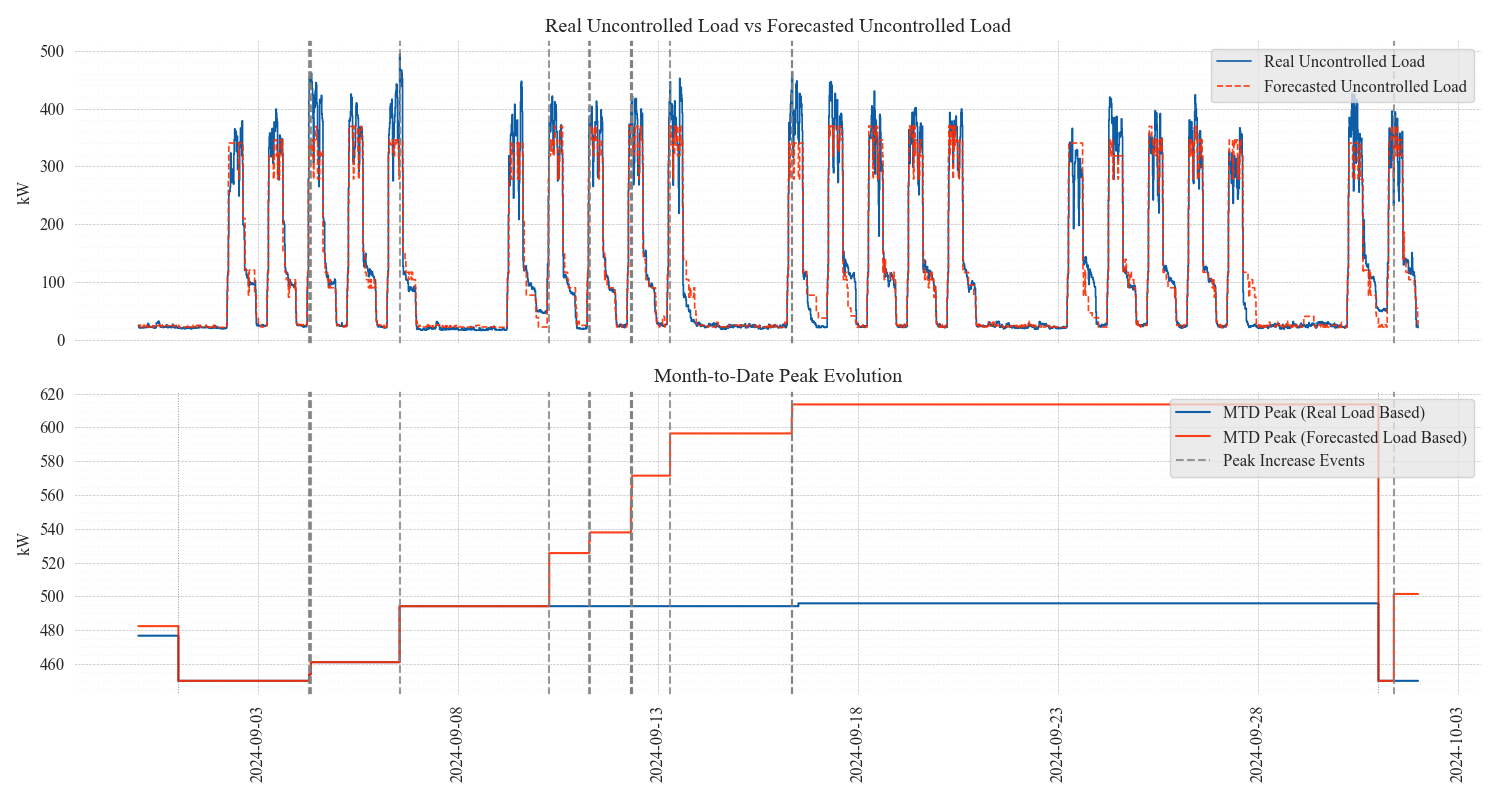}
        \caption{}
        \label{fig:mtd_peak_increase}
    \end{subfigure}

    \vspace{0.5cm}

    \begin{subfigure}{\linewidth}
        \centering
        \includegraphics[width=\linewidth]{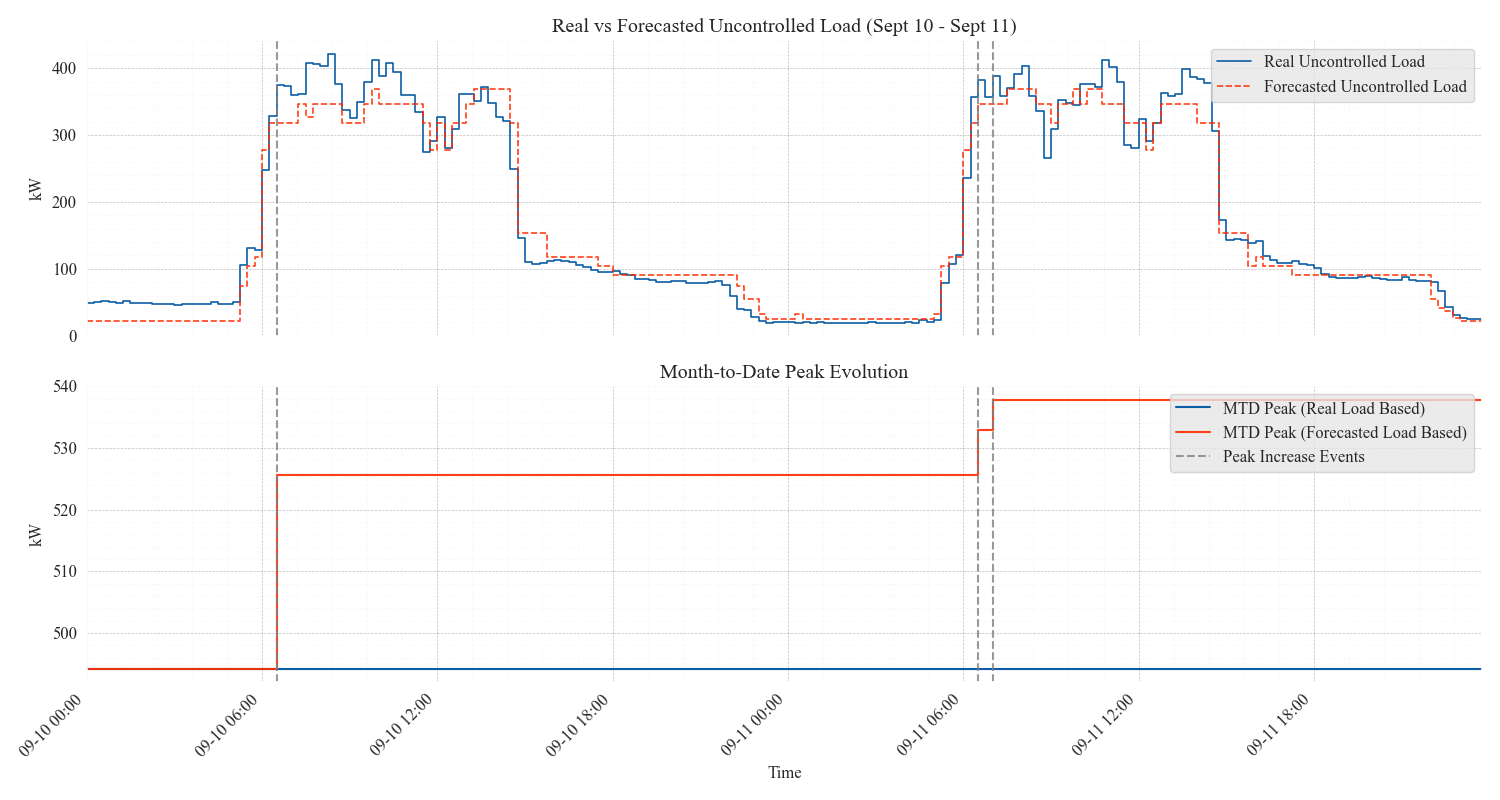}
        \caption{}
        \label{fig:mtd_peak_zoom}
    \end{subfigure}

    \caption{Impact of forecast errors on month-to-date (MTD) peak formation in the fixed-price scenario. Panel (a) shows the real and forecasted uncontrollable load together with the resulting evolution of the MTD peak. Vertical dashed lines indicate events where load-underestimation errors lead to new peak levels. Panel (b) provides a detailed view of one such event, illustrating how load underestimation can trigger an unintended increase in the MTD peak.}
    \label{fig:mtd_peaks}
\end{figure}

Here, underestimation of the uncontrollable load is particularly critical. If the forecasted load is too low, the optimizer may schedule chopping at times that appear safe from a peak perspective. In reality, however, the resulting total load can exceed the previously observed maximum and create a new billing-period peak.
  In contrast, load overestimation is less critical for the peak component: it may lead to overly conservative scheduling and missed opportunities for chopping, but it does not directly induce a peak increase. Such effects become relevant mainly during phases of high heat demand with sustained chopper operation.
The time-series example presented in Figure~\ref{fig:mtd_peaks} illustrates how load-underestimation events can trigger unintended increases in peak demand.

\paragraph{Dynamic-price scenario}
In the dynamic-price case, the situation becomes more complex, as the optimizer must jointly balance energy cost minimization and peak avoidance. Here, the MPC actively shifts chopping into low-price periods while still attempting to keep the total load below the current monthly peak.

Again, load underestimation is the critical mechanism for undesired peak increases. If an underestimated load coincides with a low-price period, both cost minimization and peak avoidance incentivize chopping at the same time, thereby increasing the risk of triggering a new peak. Conversely, if underestimation occurs during high-price periods, the price signal counteracts the tendency to chop and may partially mitigate the peak risk. Overestimation remains primarily a source of suboptimal energy costs but is typically less critical with respect to peak formation.

The slightly lower forecast-error sensitivity observed in the dynamic-price scenario may be explained by the two-part objective function. While peak avoidance strongly depends on the load forecast, the selection of low-price periods remains partly determined by the exogenous price signal and is therefore less affected by forecast inaccuracies. The relative importance of these effects depends on the tariff design and the ratio between energy-related and peak-related charges, which were not varied in the present study.

\subsection{Peak Increments as the Technical Driver of Cost Increases}
\label{subsec:peak_increment}

\begin{figure}[H]
    \centering
    \includegraphics[width=\linewidth]{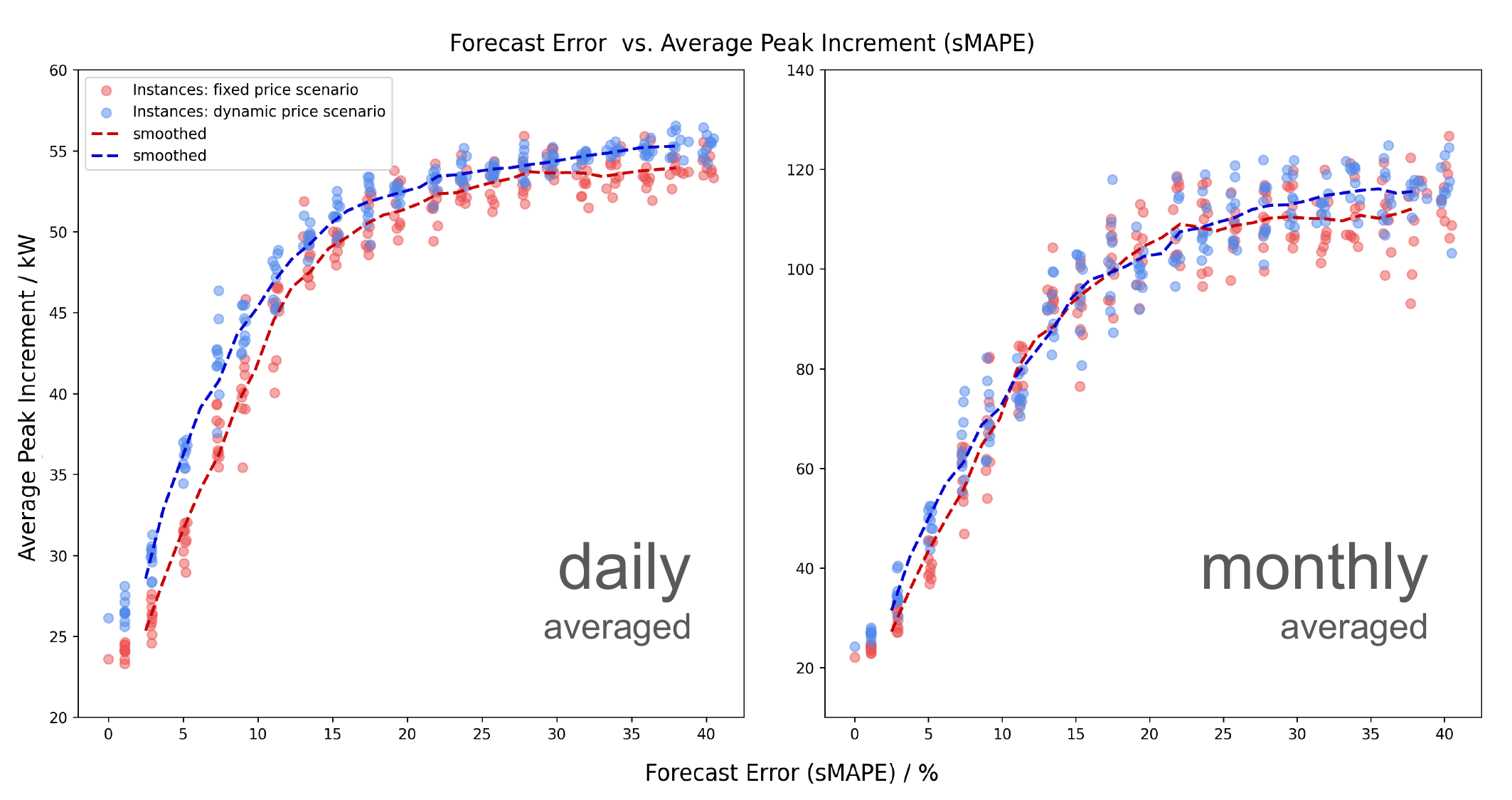}
    \caption{Relationship between load forecast error (sMAPE) and the resulting average daily (left) and monthly (right) peak increment for fixed and dynamic price scenarios.}
    \label{fig:peakIncrementAnalysis}
\end{figure}

The strong cost sensitivity to forecast errors observed in Figure~\ref{fig:cost_vs_error_synthetic} can be traced back to the formation of additional peak loads within the billing period. To make this mechanism explicit, Figure~\ref{fig:peakIncrementAnalysis} shows the average daily and monthly peak increment as a function of the load forecast error (sMAPE) for both the fixed- and dynamic-price scenarios.

Here, a peak increment is defined as the difference between (i) the peak load resulting from optimal chopper scheduling under a perfect load forecast and (ii) the peak load resulting from scheduling based on an imperfect forecast. For the present analysis, this quantity is evaluated either on a daily basis (\textit{daily peak increment}) or over an entire billing period (\textit{monthly peak increment}) and subsequently averaged across all realizations.

Three effects can be observed. First, the average \textit{daily} peak increment increases with forecast error but remains relatively moderate over the entire error range (up to approximately 55~kW). In contrast, the \textit{monthly} peak increment grows much more strongly, reaching values above 110~kW. This behavior suggests that forecast errors only occasionally create additional peak events on a daily basis. However, since peak-demand charges depend on the single highest load observed within a billing period, even a small number of extreme peak events can accumulate into substantially larger monthly peak increments.

Second, a clear saturation effect can be observed for both the daily and monthly peak increments. This mirrors the saturation already identified in the cost-error relationship (Figure~\ref{fig:cost_vs_error_synthetic}) and indicates that the observed cost increase is primarily a consequence of forecast-error-induced peak accumulation. Beyond a certain forecast error level, additional inaccuracies no longer systematically generate higher peak increments. The peak increment is naturally bounded by the maximum additional load introduced by the chopper ($P_{\text{ch}}$).

Third, the average daily peak increments are slightly larger in the dynamic-price scenario than in the fixed-price scenario. This reflects the fact that the dynamic-price optimization not only seeks to avoid peak creation but also exploits periods with low electricity prices. Consequently, the optimizer may accept a somewhat higher peak risk in exchange for lower procurement costs. Interestingly, this difference becomes much smaller when monthly peak increments are considered. One possible explanation is that once a sufficiently high peak has been established within a billing period, subsequent scheduling decisions become less constrained by peak avoidance. In the dynamic-price scenario, this may allow the optimizer to exploit low-price periods more freely, partially compensating for earlier forecast-induced peak increases.

\subsection{Schedule Comparisons}
\label{subsec:scheduling_comparison}

Interestingly, the pronounced peak-driven cost effects observed in the previous sections are not associated with fundamentally different operating schedules. Since the total amount of wood-chip production is largely determined by the heat demand, the overall chopper runtime remains similar across all forecast scenarios. Forecast errors therefore primarily affect the timing of chopper activations rather than the total amount of operation.

A comparison of the binary chopper activation schedules obtained with perfect and imperfect forecasts shows that the fraction of mismatched control actions remains within a relatively narrow range across all investigated forecasting methods. Restricting the analysis to operational periods (weekdays 05:00--17:00), the share of differing ON/OFF decisions lies between approximately 16.2\,\% and 17.7\,\% (see Appendix~\ref{sec:app_extended_schedule_comparison}).

\begin{figure}[H]
\centering
\includegraphics[width=1\linewidth]{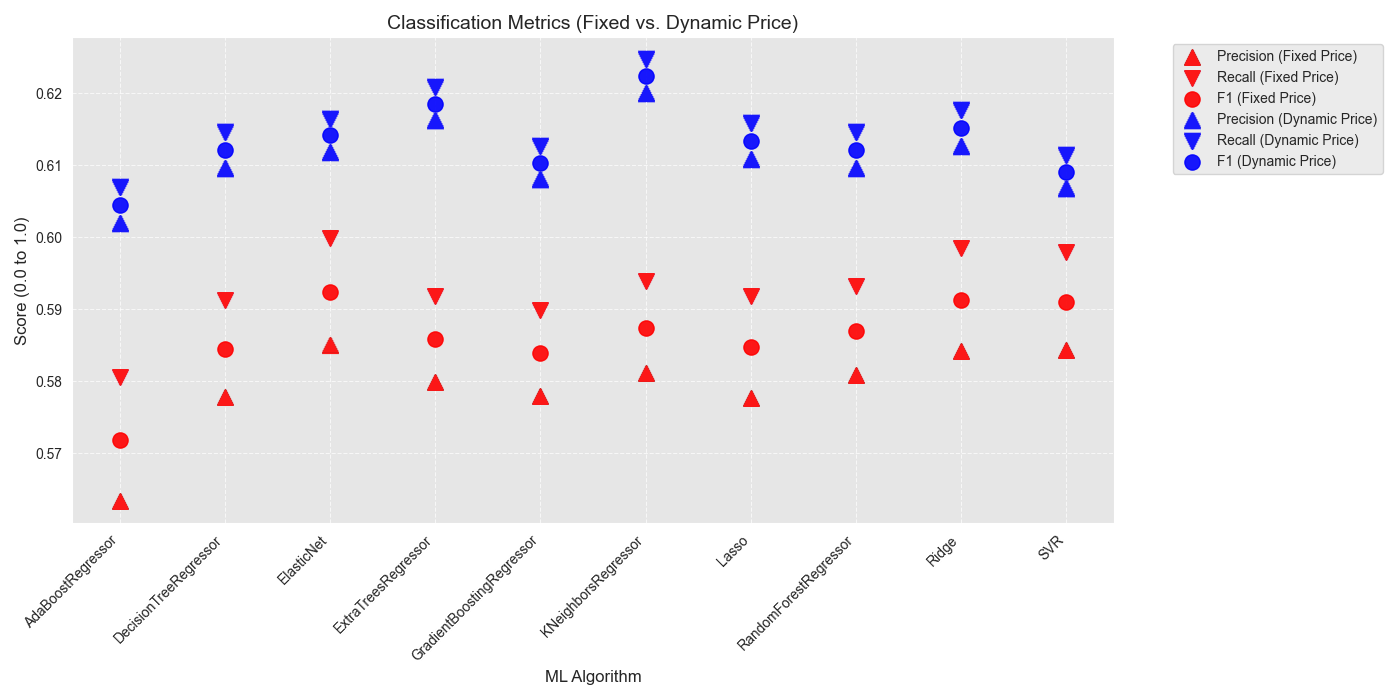}
\caption{Classification metrics (Precision, Recall, and F1 Score) for predicting binary chopper activations across ten machine-learning forecasting methods under fixed and dynamic pricing scenarios.}
\label{fig:classification_metrics}
\end{figure}

To further characterize these timing differences, the scheduling problem can be interpreted as a binary classification task in which the schedule obtained under perfect forecasts serves as the reference. Figure~\ref{fig:classification_metrics} summarizes the resulting Precision, Recall, and F1 scores for all investigated forecasting methods under fixed and dynamic pricing.

Several observations can be made. First, Precision, Recall, and F1 scores remain within a relatively narrow range across all forecasting methods and pricing scenarios. This confirms that forecast errors do not fundamentally alter the operating strategy of the MPC but mainly introduce moderate temporal shifts in the activation schedule.

Second, Recall is consistently slightly higher than Precision. Given that the total chopper runtime is largely determined by the heat demand, this difference should not be interpreted as a major change in operating intensity. Instead, it indicates a slight tendency of forecast-induced scheduling errors to shift activations in time, resulting in additional activations at some time steps and corresponding missing activations at others.

Third, the schedules obtained under dynamic pricing are slightly more similar to the perfect-forecast schedules than those obtained under fixed pricing, as reflected by the consistently higher classification metrics. One possible explanation is that the dynamic-price objective contains a deterministic price-driven component in addition to the forecast-sensitive peak-avoidance objective. Whenever peak constraints are not binding, the timing of chopper operation is largely determined by the exogenous price signal, reducing the influence of load forecast errors on the resulting schedule.

To benchmark the capability of the ML models against theoretical limits, a broader evaluation using synthetic forecasts with systematically increasing noise levels was conducted. As detailed in Appendix~\ref{sec:app_extended_schedule_comparison}, the classification performance achieved by the ML models is comparable to that of highly degraded synthetic forecast classes, highlighting the inherent difficulty of predicting the exact timing of 15-minute operational intervals.

Overall, these results indicate that forecasting methods with very similar schedule-similarity metrics can nevertheless produce substantially different economic outcomes. The economic impact therefore depends less on how often scheduling decisions differ and more on whether these deviations occur during peak-critical periods. This observation is consistent with the results of Section~\ref{subsec:peak_increment}, which identified peak formation rather than overall schedule deviation as the primary driver of cost increases.

\subsection{Comparison of Machine-Learning Forecasting Methods from an MPC Perspective}
\label{sec:ml_comparison}

After analyzing the general relationship between forecast errors and MPC cost performance, we now compare the individual ML forecasting methods with respect to their economic performance within the MPC framework. Rather than focusing on statistical forecast accuracy alone, the objective is to assess how different forecasting methods affect the resulting monthly operating costs when embedded in the rolling-horizon optimization.

\begin{figure}
    \centering
    \includegraphics[width=\linewidth]{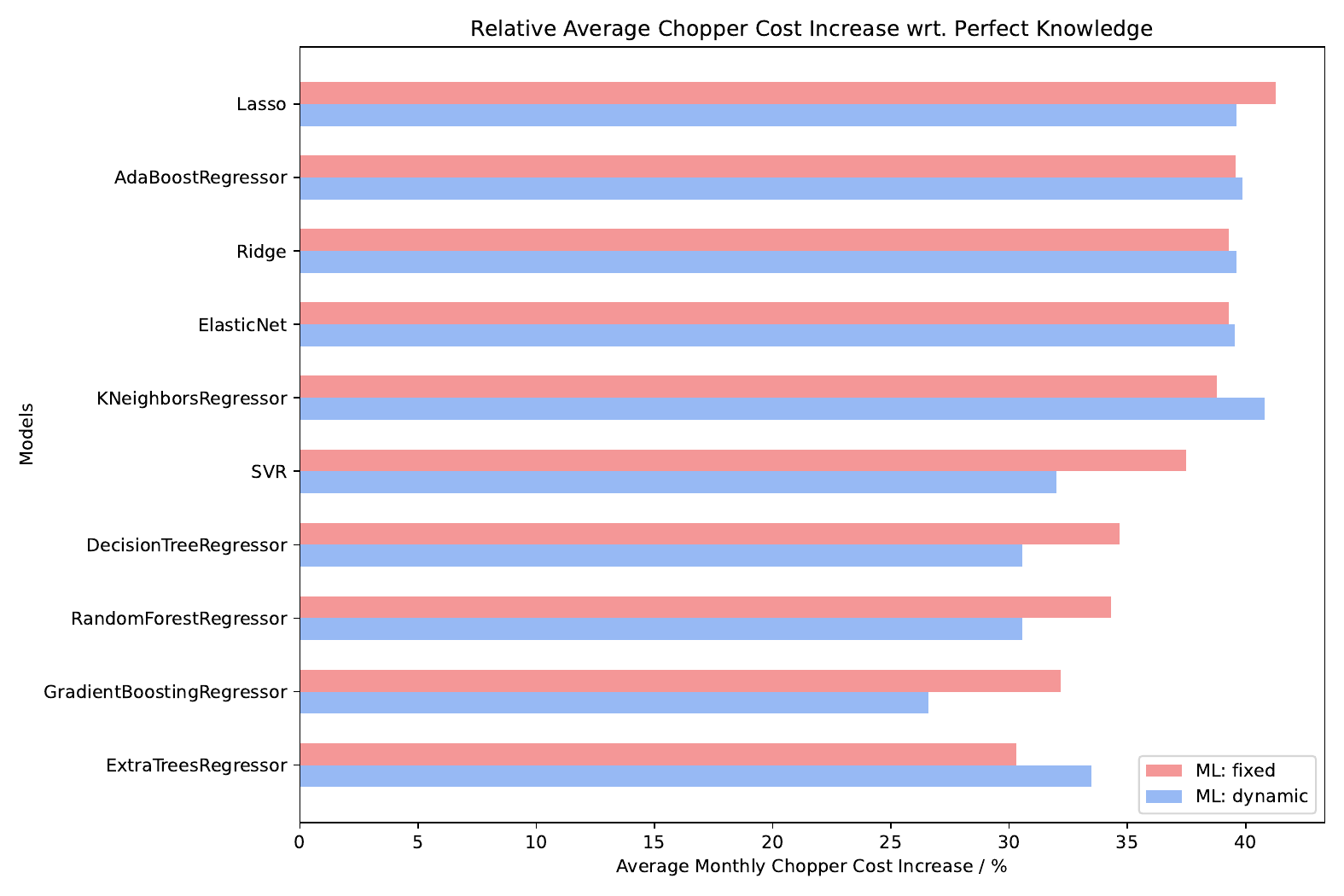}
    \caption{Average relative increase of monthly chopper operating cost for different machine-learning load forecasting methods with respect to the perfect-forecast benchmark, for fixed and dynamic electricity price scenarios.}
    \label{fig:ml_cost_comparison}
\end{figure}

Figure~\ref{fig:ml_cost_comparison} summarizes the average relative increase in monthly chopper operating cost for all investigated ML methods relative to the perfect-forecast benchmark, for both fixed-price and dynamic-price scenarios. 
All forecasting methods result in noticeable cost increases compared to the perfect-forecast case. 
Depending on the model, the additional cost ranges from approximately 30.3\,\% to 41.3\,\% under fixed pricing and from about  26.6\,\% to 40.8\,\% under dynamic pricing. This highlights the economic relevance of forecast quality for MPC-based industrial energy management.

Under fixed electricity prices, four methods - namely the ExtraTreeRegressor, DecisionTreeRegressor, GradientBoostingRegressor, and RandomForestRegressor - exhibit very similar MPC performance, with cost increases lower than 35\,\%. This indicates that, in the absence of price signals, different forecasting model structures can lead to comparable operational cost outcomes when embedded in the MPC. The remaining methods show noticeably higher average cost penalties.

For the dynamic-price scenario, the same group of methods again shows the lowest cost penalties, but clearer differences between them emerge. In particular, the GradientBoostingRegressor achieves the lowest cost increase (of about 26.6\,\%), indicating superior economic performance within this group.

To relate these cost-based results to classical forecast accuracy measures, Table~\ref{tab:ml_cost_error_overview} summarizes the relative MPC cost increase together with the corresponding sMAPE and RMSE values of the load forecasts.

\begin{table*}[ht]
\centering
\caption{Overview of machine-learning forecasting methods with corresponding statistical forecast errors and relative MPC cost increase (\textbf{best}, \underline{second best}, and \textit{third best} values are highlighted).}
\label{tab:ml_cost_error_overview}
\begin{tabular}{lcccc}
\toprule
 & \textbf{sMAPE} & \textbf{RMSE} & \textbf{$\Delta$ Cost fix} & \textbf{$\Delta$ Cost dyn} \\
\textbf{Method} & [\%] &  [kW] &  [\%] & [\%] \\
\midrule
Extra Trees Regr. & \textbf{15.354} & \textbf{32.410} & \textbf{30.296} & 33.474 \\
Gradient Boosting & \underline{15.941} & \underline{33.070} & \underline{32.192} & \textbf{26.574} \\
Random Forest & \textit{15.972} & \textit{34.368} & \textit{34.314} & \textit{30.566} \\
Support Vector Regr. & 16.565 & 36.908 & 37.472 & 31.989 \\
Decision Tree & 17.630 & 37.281 & 34.684 & \underline{30.563} \\
K-Nearest Neighbors & 21.689 & 43.791 & 38.794 & 40.801 \\
AdaBoost & 34.945 & 50.892 & 39.573 & 39.868 \\
Lasso Regression & 43.217 & 57.119 & 41.283 & 39.625 \\
Ridge Regression & 46.966 & 56.456 & 39.281 & 39.624 \\
ElasticNet & 47.909 & 56.649 & 39.281 & 39.551 \\
\bottomrule
\end{tabular}
\end{table*}

\begin{figure}
    \centering
    \includegraphics[width=\linewidth]{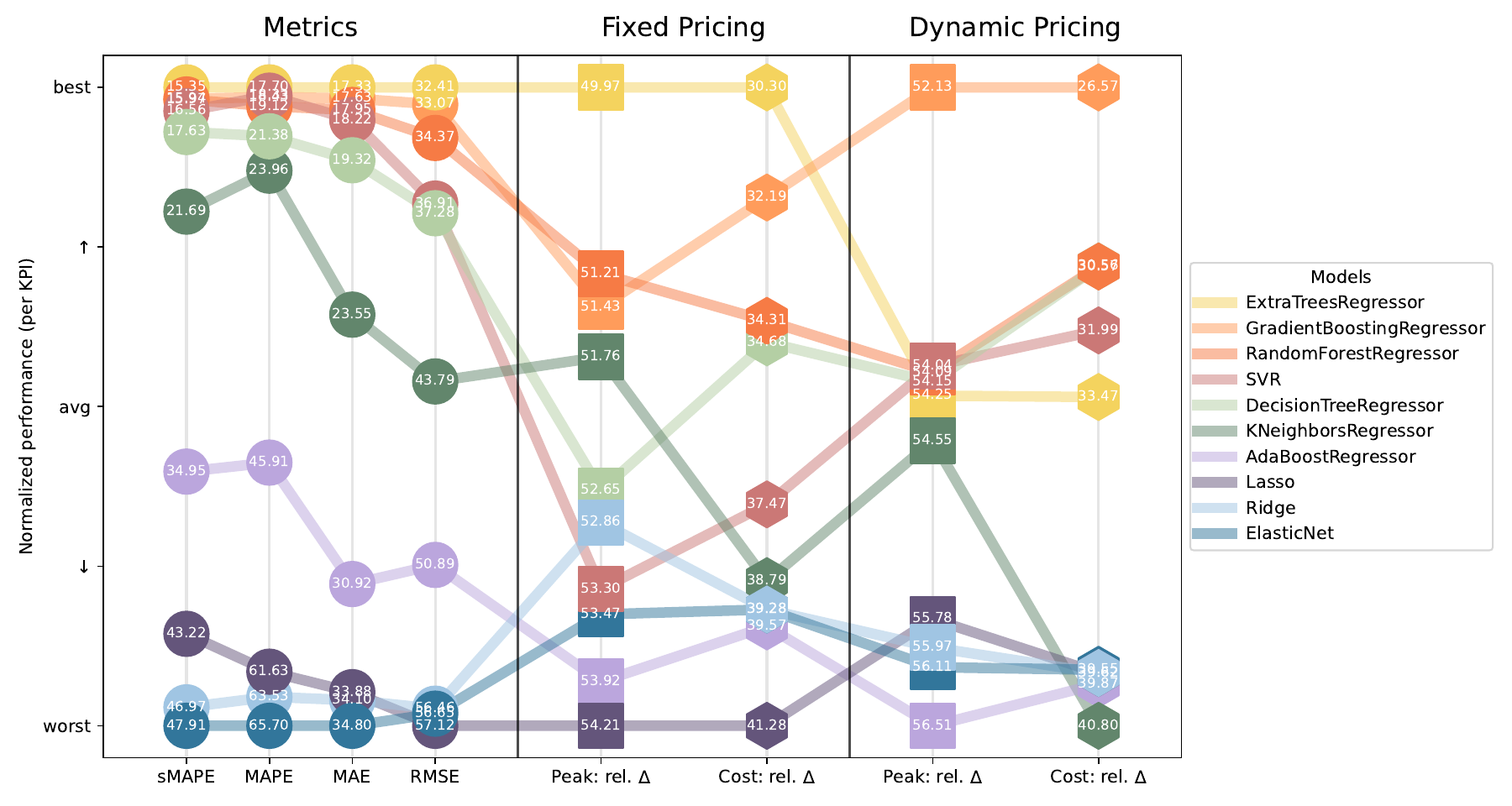}
    \caption{Normalized comparison of statistical forecast accuracy metrics and resulting MPC performance indicators (peak and cost increase) for all investigated ML forecasting methods under fixed and dynamic pricing.}
    \label{fig:ml_cost_comparison_norm}
\end{figure}

Figure~\ref{fig:ml_cost_comparison_norm} provides a normalized overview of classical forecast accuracy metrics and the resulting peak metrics and cost penalties for fixed and dynamic pricing. Models with poor statistical forecasting performance (e.g., linear models such as Lasso, Ridge, and ElasticNet) also perform poorly in terms of economic MPC outcomes under both fixed and dynamic pricing. However, among the better-performing forecasting models, the relationship between statistical accuracy and economic performance becomes less direct. Methods with similarly good sMAPE and MAPE values can lead to noticeably different cost penalties, and models that perform well under fixed-price conditions do not necessarily achieve the best results under dynamic pricing (e.g. ExtraTreesRegressor) or vice versa (GradientBoostingRegressor). A noticeable  example is the KNeighborsRegressor, which exhibits reasonable statistical accuracy but results in comparatively high cost penalties in both pricing scenarios. Overall, the results indicate that classical forecast error metrics alone are not sufficient to assess the suitability of forecasting models for MPC-based operation under peak demand tariffs.

\subsection{Synthetic vs.\ ML Forecast Errors: Suitability of Noise-Based Forecasts}
\label{sec:synthetic_vs_real}

Part of the above analysis relies on synthetically generated load forecasts, created by adding random noise to the measured load signal in order to obtain controlled forecast error levels. This enables a systematic investigation of how forecast inaccuracies influence MPC performance. At the same time, it raises the question of how representative such noise-based forecasts are compared to real machine-learning (ML) forecasts.

This can be assessed using Figure~\ref{fig:cost_vs_error_synthetic}, where  results obtained with  synthetic noise-based forecasts are shown together with those obtained using ML-based forecasts. The ML results lie well within the cloud spanned by the synthetic forecasts for both fixed-price and dynamic-price scenarios. Moreover, they follow the same monotonic and saturating relationship between forecast error and cost increase observed for the noise-based ensemble, without any obvious systematic deviations.

These results indicate that noise-based forecasts provide a reasonable approximation for analyzing the sensitivity of MPC performance to forecast inaccuracies in the given use case. However, synthetic noise cannot reproduce method-specific error structures, temporal correlations, or systematic biases present in real forecasts. Consequently, noise-based forecasts are primarily useful for methodological sensitivity analysis, while real forecasting models remain necessary to evaluate absolute performance in practical applications.

\subsection{Limitations and Scope of the Analysis}
\label{sec:limitations}

The results presented in this study are subject to several limitations that should be considered when interpreting the findings and transferring them to other applications.

\paragraph{Data basis and representativeness}
The analysis is based on a single industrial case study with a specific load profile, process structure, and billing scheme. Although a large number of synthetic and machine-learning-based forecast variants were evaluated, all simulations rely on one underlying demand time series and one seasonal realization. The reported quantitative cost impacts and peak sensitivities should therefore not be assumed to directly transfer to other sites, industries, or climatic conditions without further validation.

\paragraph{Assumptions on system modeling and price signals}
The MPC formulation assumes perfect knowledge of process dynamics, system constraints, and electricity price signals. Forecast uncertainty is introduced only for the uncontrollable electrical load, while all other model components are treated as exact. In practical operation, additional uncertainties in process behavior, measurements, and price forecasts may further influence MPC performance.

\paragraph{Scope of MPC formulation and parameterization}
The study considers a single MPC formulation and parameter set, including prediction horizon, chopper power limits, storage constraints, and penalty structure. The sensitivity of the results with respect to alternative MPC formulations, different weightings between energy and peak objectives, or modified technical constraints has not been systematically investigated. Consequently, the quantitative error–cost relationships identified here may depend on the specific MPC configuration.

\paragraph{Characterization of forecast errors}
Forecast errors are primarily characterized using aggregated statistical metrics (sMAPE) and their impact on monthly cost and peak formation. A more detailed distinction between different error types, such as timing errors versus magnitude errors, is not explicitly analyzed. While the results indicate that peak-related underestimation events dominate the economic impact, a systematic classification of error patterns remains an open research question.

\paragraph{Use cases and tariff structures}
The analysis considers two MPC use cases: a fixed electricity price scenario and a dynamic price scenario, both including a monthly peak-demand charge. While these cases reveal different sensitivities to forecast errors, they do not cover the full range of tariff structures encountered in practice. In particular, only one ratio between energy-related and peak-related charges was considered. The sensitivity to forecast errors may therefore differ under alternative tariff designs, which should be investigated in future work.

\paragraph{Synthetic versus real-world forecasts}
Synthetic noise-based forecasts are generated by perturbing the true load signal and therefore do not originate from an independent forecasting process. Although the comparison with real machine-learning forecasts suggests that this approach is suitable for systematic sensitivity analyses, it cannot replace comprehensive real-world forecasting studies based on long-term operational data.

Overall, the present study should be understood as a structured sensitivity analysis that reveals characteristic mechanisms linking forecast errors, peak formation, and economic MPC performance, rather than as a basis for universally transferable quantitative results.

\section{Conclusion}
\label{sec:conclusion}

This study analyzed the impact of load forecast errors on the economic performance of model predictive control (MPC) for industrial demand-side management under peak-demand tariffs. The results show that forecast inaccuracies can lead to substantial cost penalties compared to the perfect-forecast benchmark, highlighting the strong dependence of MPC-based control strategies on forecast quality.

The analysis further reveals a nonlinear relationship between forecast accuracy and economic performance: while improved forecasts generally reduce operating costs, the benefit saturates beyond a certain accuracy level. Moreover, the results indicate that forecast errors occurring during peak-critical periods can cause disproportionately large cost increases. Fixed-price and dynamic-price scenarios were affected differently by forecast errors. While the fixed-price scenario showed a slightly higher sensitivity, part of the forecast-induced cost penalties could be compensated in the dynamic-price scenario through price-driven scheduling flexibility.

The comparison of machine-learning forecasting methods demonstrates that classical statistical accuracy metrics only partially explain economic MPC performance. While poor statistical forecasts consistently lead to high cost penalties, methods with similar statistical accuracy can still differ significantly in their economic impact.

Future work should therefore focus on a more detailed characterization of forecast error patterns and their relevance for MPC operation. In addition, investigating alternative MPC formulations that explicitly account for forecast uncertainty, as well as adaptive approaches that learn systematic forecast biases during operation, represents a promising direction for improving the robustness of MPC-based industrial energy management.

Overall, the findings underline that forecasting methods for MPC-based energy management should not be evaluated solely by statistical accuracy metrics, but also by their impact on operational decision quality and economic performance.

\section*{Acronyms}
\begin{acronym}[Bash]
	\acro{ML}{Machine Learning}
	\acro{MPC}{Model Predictive Control}
	
	\acro{sMAPE}{Symmetric Mean Absolute Percentage Error}
	\acro{MAPE}{Mean Absolute Percentage Error}
	\acro{MAE}{Mean Absolute Error}
	\acro{RMSE}{Root Mean Square Error}
	\acro{MSE}{Mean Square Error}
	\acro{relMAE}{relative (divided by mean load) MAE}
	
	\acro{kNNR}{\textit{k}-Neighbors Regressor}
	\acro{SVR}{Support Vector Regressor}
	\acro{DTR}{Decision Tree Regressor}
	\acro{ETR}{Extra Trees Regressor}
	\acro{RFR}{Random Forest Regressor}
	\acro{GBR}{Gradient Boosting Regressor}
	\acro{ABR}{AdaBoost Regressor}
\end{acronym}

\section*{Acknowledgements}
Funded by the German Federal Ministry for Economic Affairs and Energy (BMWE) under the project \textit{FlexGUIde} (grant number 03EI6065C for Hochschule Offenburg, 03EI6065D for Fraunhofer IPA).

\section*{Author Contributions}

\textbf{Lukas Baur:} Conceptualization, Methodology, Software, Data Curation, Formal Analysis, Writing – Original Draft, Review \& Editing, Visualization. 
\textbf{Amine Aamoume:} Conceptualization, Methodology, Software, Data Curation, Formal Analysis, Writing – Original Draft, Review \& Editing, Visualization. 
\textbf{Alexander Sauer:}  Writing – Review, Resources, Funding Acquisition, Supervision. 
\textbf{Michael Schmidt:} Conceptualization, Methodology, Formal Analysis, Writing – Original Draft, Review \& Editing, Funding Acquisition, Supervision, Project Administration.


\section*{Declaration of generative AI and AI-assisted technologies in the manuscript preparation process}
During the preparation of this work, the authors used ChatGPT 5.6 and 5.4 (both locally hosted) for manuscript drafting and proofreading, figure code enhancement, and language improvement. After using this tool/service, the authors reviewed and edited the content as needed and take full responsibility for the content of the published article.

\bibliographystyle{elsarticle-num}
\bibliography{bib}

\onecolumn
\pagebreak
\appendix

\section{Notation for MPC formulation}
\label{sec:MPC_notation}

Table~\ref{tab:notation} lists all symbols used in this paper and provides a description of each.

\begin{table*}[ht]
\centering
\caption{Notation used in the MPC formulation.}
\label{tab:notation}
\begin{tabular}{ll}
\hline
\textbf{Symbol} & \textbf{Description} \\
\hline
$\Delta t$ & Sampling time (0.25 h) \\
$k$ & Intra-day step index ($k=0,\dots,N-1$) \\
$N$ & Prediction horizon length (48 h, i.e., 192 steps)\\
$N_c$ & Control/implementation horizon (24 h, i.e., 96 steps) \\
$d$ & Day index ($d=1,2,\dots,N_d$) \\
$N_d$ & Number of days in billing period \\
$x_{k|d}$ & Silo inventory at step $k$ on day $d$ [m$^3$] \\
$u_{k|d}$ & Chopper ON/OFF control input (1 = ON, 0 = OFF) \\
$z_{k|d}$ & Startup indicator (binary) \\
$P_{\text{tot},k|d}$ & Total electrical power at step $k$ [kW] \\
$P^{\max}_d$ & Maximum peak during the period of days $1,2,\dots,d$ [kW] \\
$\hat P^{\max}_d$ & Maximum anticipated peak over days $d$ and $d+1$ [kW] \\
$P_{\text{ch}}$ & Rated electrical power of chopper [kW] \\
$\hat{p}_{k|d}$ & Forecast uncontrollable electrical load [kW] \\
$p_{k|d}$ & Realized uncontrollable electrical load [kW] \\
$\hat{\pi}_{k|d}$ & Forecast electricity price [\euro/kWh] \\
$\pi_{k|d}$ & Realized electricity price [\euro/kWh] \\
$\pi_{\text{peak}}$ & Demand tariff [\euro/kW] \\
$\hat{c}_{k|d}$ & Forecast chip consumption rate [m$^3$/step] \\
$c_{k|d}$ & Realized chip consumption rate [m$^3$/step] \\
$\alpha$ & Conversion factor from energy to chip volume [m$^3$/kWh] \\
$r$ & Chip production per step [$\text{m}^3$/step] \\
$\zeta_d^-, \zeta_d^+$ & Slack variables for end-of-day inventory band \\
$W_{k|d}$ & Weekend flag (1 = weekend, 0 = weekday) \\
$U_{k|d}$ & Working-hours flag (1 = working hours, 0 = otherwise) \\
$s_{\min}, s_{\max}$ & Minimum and maximum silo capacity [m$^3$] \\
$s_{target,d}$ & Dynamic lower bound of the target level [m$^3$] \\
$\hat{x}^{\text{meas}}_d$ & Measured initial silo state at day $d$ [m$^3$] \\
\hline
\end{tabular}
\end{table*}

\section{MPC formulation} \label{app:MPC-formulation}
The optimization is subject to the following conditions:
\begin{subequations}\label{eq:mpc-constraints}
\begin{align}
x_{k+1|d} &= x_{k|d} + r\,u_{k|d} - \hat c_{k|d}, \label{eq:dyn}\\
x_{0|d} &= \hat{x}_d^{\text{meas}}\label{eq:init}\\
s_{\min} &\leq x_{k|d} \leq s_{\max}, 
\label{eq:bounds}\\
x_{N_c|d} + \zeta^-_d &\geq s_{target,d}, \quad x_{N_c|d} - \zeta^+_d \leq 55,
\label{eq:eod}\\
s_{target,d} &= 
\begin{cases} 
    x_{0|d} + 6.8 & \text{if } x_{0|d} < 34 \\
    40 & \text{otherwise}
\end{cases}
\label{eq:dynamictarget}\\
u_{k|d} &= 0 \ \text{if } W_{k|d}=1, \label{eq:weekend}\\
u_{k|d} &= 0 \ \text{if } W_{k|d}=0 \wedge U_{k|d}=0, \label{eq:workhours}\\
z_{0|d} &= u_{0|d}, \label{eq:z0}\\
z_{k|d} &\geq u_{k|d} - u_{k-1|d}, \label{eq:startups}\\
u_{k|d} + u_{k+1|d} &\geq 2z_{k|d}, \label{eq:minruntime}\\
\hat P_{\text{tot},k|d} &= \hat p_{k|d} + u_{k|d} P_{\text{ch}}, \label{eq:ptot}\\
\hat P^{\max}_d &\geq \hat P_{\text{tot},k|d} ,  \qquad k=0,\dots,N-1 \label{eq:daily-peak}\\
\hat P^{\max}_d &\geq P^{\max}_{d-1}, \qquad P^{\max}_{0}:=P^{\max}_{\mathrm{base}},\label{eq:monthly-peak}\\
u_{k|d} &\in\{0,1\},\quad z_{k|d}\in\{0,1\},
\quad \zeta^-_d,\zeta^+_d \geq 0. \label{eq:domains}
\end{align}
\end{subequations}

Equation~\eqref{eq:dyn} defines the inventory dynamics, which is a simple balance relation where the chip production per step is given by $r=\alpha P_{\text{ch}}\Delta t$. Here, $\alpha$ [m$^3$/kWh] is the conversion factor that links the electrical energy 
consumed by the chopper to the volume of chips produced. 
The initial condition \eqref{eq:init} uses a measurement $\hat{x}_d^{\text{meas}}$ of the silo inventory at the beginning of day $d$.
Constraint~\eqref{eq:bounds} enforces silo bounds, while~\eqref{eq:eod} specifies the end-of-day target band with slack variables and dynamic target level. 
The target level is defined in~\eqref{eq:dynamictarget} as a state-dependent target that prioritizes recovery when inventory is low. If the initial silo level $x_{0|d}$ is below the critical threshold of 34, the target is set to the current level plus a fixed recovery step of 6.8 to ensure gradual refilling; otherwise, the standard target level of 40 is maintained. Calendar and working hour restrictions are given in~\eqref{eq:weekend}–\eqref{eq:workhours}. The startup logic and minimum runtime of 30 min are modeled by~\eqref{eq:z0}–\eqref{eq:minruntime}. Equations~\eqref{eq:daily-peak} and \eqref{eq:monthly-peak} keep track of the anticipated and realized month-to-date peak demand within the billing period.
At the beginning 
of the billing period, the peak variable is initialized with a baseline value, 
i.e.,\ $P^{\max}_{0}:=P^{\max}_{\mathrm{base}}$, to avoid overly 
conservative behavior at the start of the month. The baseline can be chosen from 
historical peak values or forecasted early-month loads, representing a realistic 
minimum peak that is expected to occur in any case.
In this work, 450 kW was chosen each month as a suitable guess based on recent years.
Note that during the current optimization for day $d$ this maximum $\hat P^{\max}_d$ still relies on the forecast $\hat p_{k|d}$ and is therefore marked with a hat, whereas $P^{\max}_{d-1}$ already relies on the real uncontrolled power $p_{k|d-1}$ of the previous day.
Finally, variable domains are stated in~\eqref{eq:domains}. All constraints apply over the respective ranges $d=1,\dots,N_{d}$ and $k=0,\dots,N-1$ or $k=0,\dots,N_c-1$ as indicated in the text.

\section{Forecast Accuracy Comparison: Day-Ahead vs. Two-Day-Ahead}
\label{sec:appendix_twoday_vs_one_day_ahead}

\begin{figure}[H]
\centering
\includegraphics[width=1.0\linewidth]{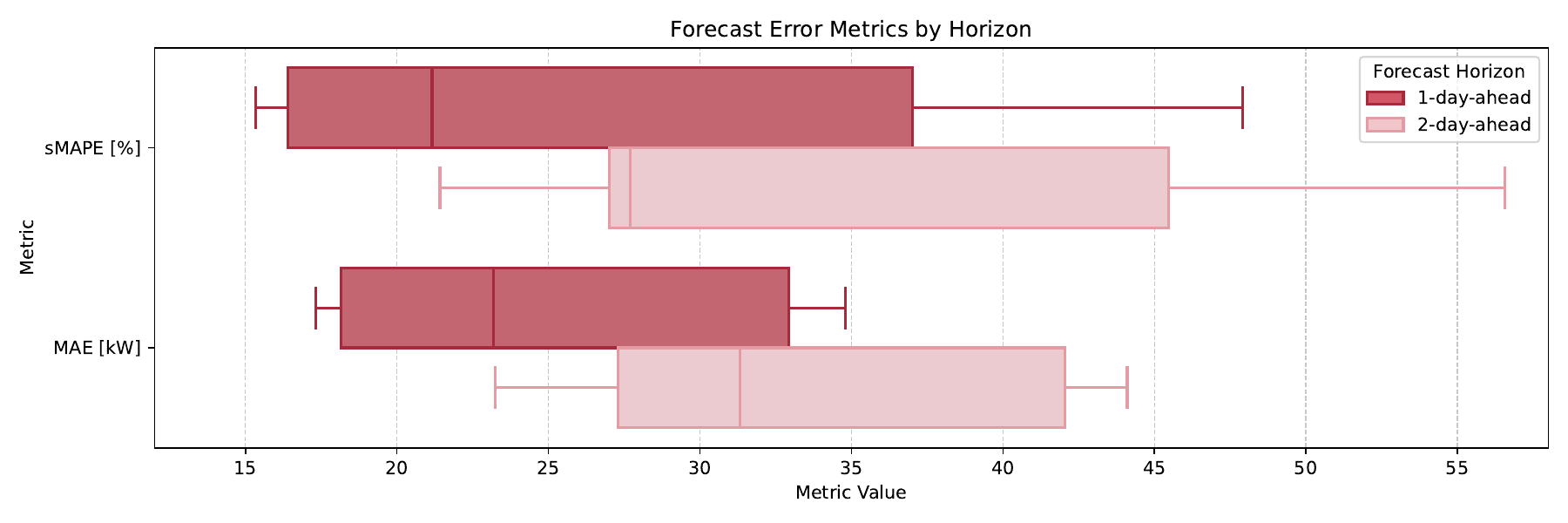}
\caption{Results of the ML-forecast benchmark focusing on the comparison between day-ahead and two-day-ahead metrics. Evaluated for the two key metrics \ac{sMAPE} and \ac{MAE}}
\label{fig:boxplot_ml_experiments}
\end{figure}

In addition to the model-specific analysis in Section~\ref{sec:forecasting_ml}, Figure~\ref{fig:boxplot_ml_experiments} compares the change of performance between the two forecast horizons and two metrics.

While the interquartile ranges of the models are very similar across the two forecast horizons, with 20.61 \%~sMAPE (MAE: 14.78) for day-ahead and 18.45 \%~sMAPE (MAE: 14.74) for 2-day-ahead, the median value differs more significantly: it increases from 21.16 \%~sMAPE (23.20 MAE) to 27.70\% sMAPE (31.33 MAE).
Similarly, the best model's value increased from 15.35\%~sMAPE (MAE: 17.33) to 21.42\%~sMAPE (MAE: 23.25).

\section{Forecast Metrics: Justifications and Definitions}
\label{sec:appendix_metrics}
\paragraph{MAE}
The \ac{MAE} is a widely used, traditional absolute metric for evaluating the performance of forecasts~\cite{8259815}. Although there is an ongoing debate about whether it should be preferred over the related \ac{RMSE}~\cite{chai2014root}, this metric was chosen due to its good interpretability. Moreover, forecast errors at individual time points are not penalized as strongly.

\paragraph{sMAPE}
In addition to absolute error measures, relative metrics are more informative when comparing methods across different datasets. 
The \ac{MAPE} is one of the most widely used relative metrics for evaluating forecasts, but it has the significant drawback that undefined or extremely large values can occur when the actual values are zero or close to zero~\cite{KIM2016669}. 
As this is the case for the dataset used in this study, the more robust and advanced \ac{sMAPE} has been applied instead.
As there are different \ac{sMAPE} definitions, the formula of the version used is included; we follow \cite{10583885}'s definition scaled to percentage,
\begin{align*}
sMAPE(p, \hat{p}) = \frac{100\%}{n} \sum_{i=1}^{n}\frac{|p_i-\hat{p}_i|}{(|p_i| + |\hat{p}_i|) / 2},
\end{align*}
where $p$ is the ground truth time series vector, $\hat{p}$ the prediction time series vector, and $n=|p|=|\hat{p}|$.

\section{Model Choices}
\label{sec:appendix_models}
Due to their computational efficiency~\cite{Diakonikolas2018Efficient, Tay2021Elastic} and straightforward implementation~\cite{James2021Moving}, three linear models with regularization were included (Ridge, Lasso, ElasticNet). 
Since linear models are unable to capture complex non-linear relationships~\cite{Andersen2009Nonparametric}, the kernel-based model \ac{SVR} was included, as it is well-suited for modeling non-linear patterns and performs well even with limited data~\cite{Nguyen2022Robust}.
For similar reasons, the hyperparameter-light model \ac{kNNR} was also included.
Ensemble models strike a well-balanced compromise between computational efficiency, generalization capability, and practical applicability~\cite{Bentejac2019A}, making them well-suited for a wide range of forecasting tasks; hence, \ac{RFR}, \ac{GBR}, and \ac{ABR} were added.
Further, tree-based models (namely \ac{DTR} and \ac{ETR}) were added, as they have shown comparably good results in other time-series forecasting tasks~\cite{reina2023efficient}. 

\begin{figure}[t]
\centering
\includegraphics[width=\linewidth]{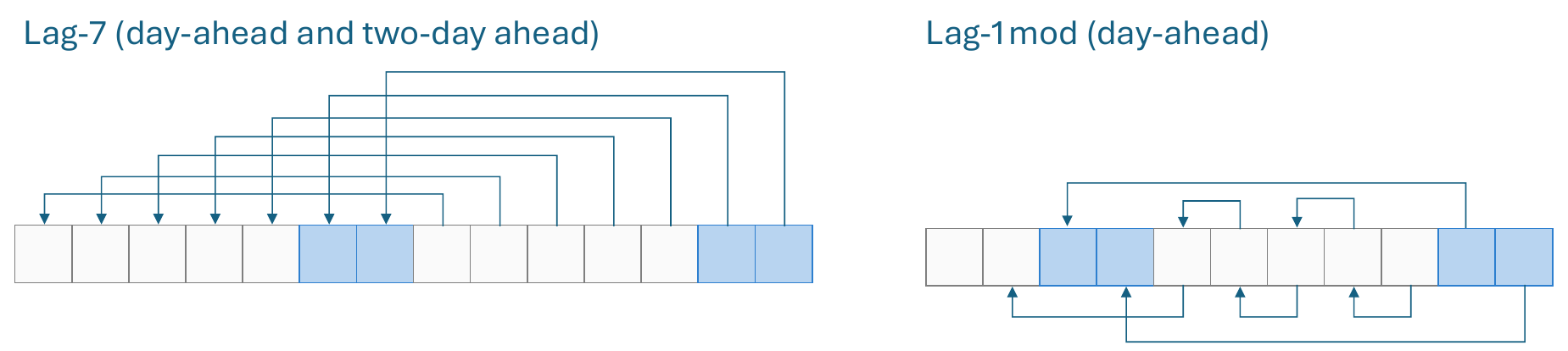}
\caption{Baselines: Gray boxes represent working days, blue boxes indicate weekends. Recent values are used for prediction. The arrow illustrates which previous data points are utilized for each day’s forecast}
\label{fig:lagged_architecture}
\end{figure}

For the lagged-values-based models, a preceding autocorrelation analysis was conducted on the load dataset. 
Daily and weekly lags proved to be particularly significant, leading to the development of the baselines \textit{Lag-7} and \textit{Lag-1mod}. 
Figure~\ref{fig:lagged_architecture} shows in schematic form how past observations are used to predict future values for the two lagged value baselines.
The former uses the corresponding day of the previous week as the forecast. 
Lag-1mod uses the previous weekday as the forecast for working days; weekends follow the same logic as the Lag-7 model. For Mondays, the last working day is used as the reference.
In the two-day-ahead setting, the Lag-1mod model was used analogously to the Lag-7 model, as the autocorrelation with the day before the previous day was weaker than with the same day of the previous week.

\section{Used Forecasting Hyperparameter}
\label{sec:hyperparam_table_sec}
Table~\ref{tab:param_grid} shows the hyperparameter combinations used. During training, all combinations in the Cartesian product were applied.
The values are based on model-typical value ranges and were drawn as a subset with uniform spacing.

\begin{table*}[ht]
\caption{Used parameters for Grid Search.}
\resizebox{\textwidth}{!}{%
\begin{tabular}{|l|l|r|}
\hline
\textbf{Model}                             & \textbf{Hyperparameter} & \textbf{Search Space}   \\ \hline
\multirow{2}{*}{SVR}                       & C                        & {[}0.01, 0.0316, 0.1, 0.316, 1, 3.1622, 10, 31.16228, 100{]}        \\ \cline{2-3} 
                                           & epsilon                  & {[}0.05, 0.1, 0.2, 0.3, 0.5, 0.65{]}     \\ \hline
\multirow{3}{*}{GradientBoostingRegressor} & n\_estimators            & {[}10, 25, 50, 75, 100, 150, 200, 250{]}          \\ \cline{2-3} 
                                           & learning\_rate           & {[}0.01, 0.1, 1{]}         \\ \cline{2-3} 
                                           & max\_depth               & {[}unbounded, 3, 4, 8, 10, 20{]}              \\ \hline
\multirow{2}{*}{RandomForestRegressor}     & n\_estimators            & {[}10, 25, 50, 75, 100, 150, 200, 250{]}          \\ \cline{2-3} 
                                           & max\_depth               & {[}unbounded, 3, 4, 8, 10, 20{]}      \\ \hline
\multirow{2}{*}{ExtraTreesRegressor}       & n\_estimators            & {[}10, 25, 50, 75, 100, 150, 200, 250{]}          \\ \cline{2-3} 
                                           & max\_depth               & {[}unbounded, 3, 4, 8, 10, 20{]}      \\ \hline
\multirow{2}{*}{AdaBoostRegressor}         & n\_estimators            & {[}10, 25, 50, 75, 100, 150, 200, 250{]}          \\ \cline{2-3} 
                                           & learning\_rate           & {[}0.01, 0.1, 1{]}     \\ \hline
\multirow{2}{*}{DecisionTreeRegressor}     & max\_depth               & {[}unbounded, 3, 4, 8, 10, 20{]}      \\ \cline{2-3} 
                                           & min\_samples\_split      & {[}2, 5, 8, 10{]}             \\ \hline
\multirow{2}{*}{KNeighborsRegressor}       & n\_neighbors             & {[}3, 5, 7, 9{]}           \\ \cline{2-3} 
                                           & weights                  & {[}uniform, distance{]} \\ \hline
Ridge                                      & alpha                    & {[}0.01, 0.0316, 0.1, 0.316, 1, 3.1622, 10, 31.16228{]}    \\ \hline
Lasso                                      & alpha                    & {[}0.01, 0.0316, 0.1, 0.316, 1, 3.1622, 10, 31.16228{]}    \\ \hline
\multirow{2}{*}{ElasticNet}                & alpha                    & {[}0.1, 1.0, 10.0{]}    \\ \cline{2-3} 
                                           & l1\_ratio                & {[}0.1, 0.5, 0.9{]}     \\ \hline
\end{tabular}%
}
\label{tab:param_grid}
\end{table*}

\section{Comparison of Metrics}
\label{sec:app_comparison_of_metrics}

\begin{figure}[H]
\centering
\includegraphics[width=1.0\linewidth]{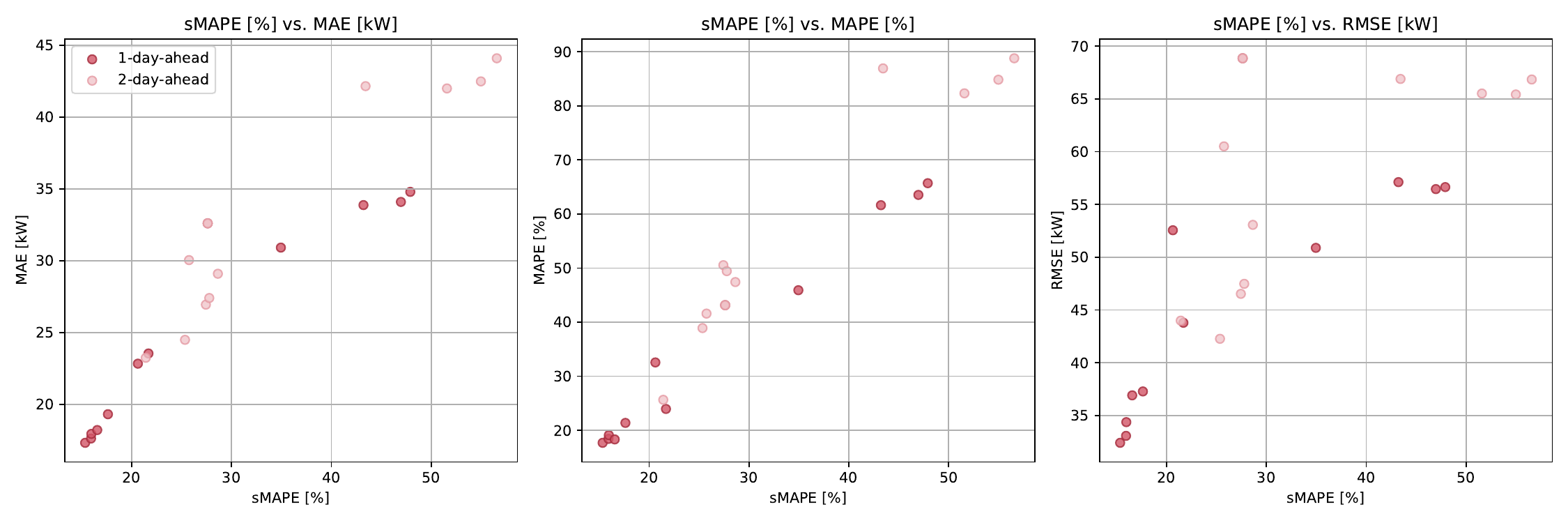}
\caption{Results of the ML-Forecast Benchmark for the different metrics. Scatterplot for the base metric \ac{sMAPE}}
\label{fig:scatter_smape_others}
\end{figure}

\begin{figure}[H]
\centering
\includegraphics[width=1.0\linewidth]{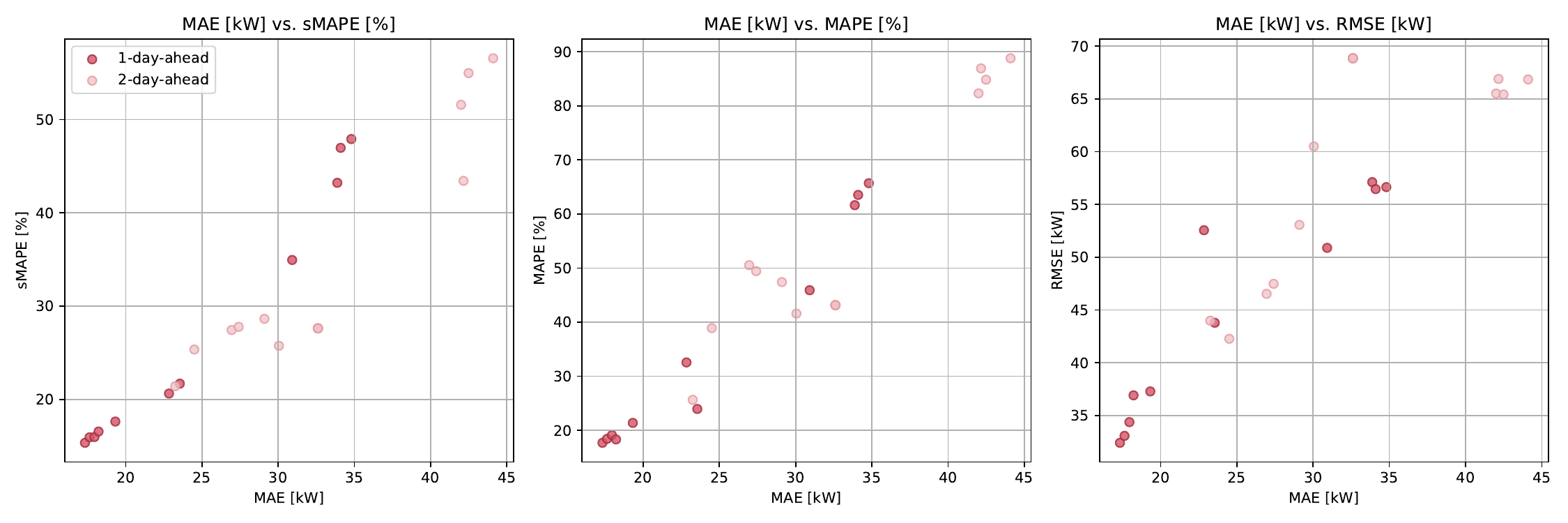}
\caption{Results of the ML-Forecast Benchmark for the different metrics. Scatterplot for the base metric \ac{MAE}}
\label{fig:scatter_mae_others}
\end{figure}

Figures~\ref{fig:scatter_smape_others} and \ref{fig:scatter_mae_others} compare the key metrics \ac{sMAPE} and \ac{MAE}  with other evaluation measures. The analysis reveals a consistent pattern: the metrics are correlated.

\section{Extended Schedule Comparison}
\label{sec:app_extended_schedule_comparison}

\begin{figure}[H]
    \centering
    \includegraphics[width=1.0\linewidth]{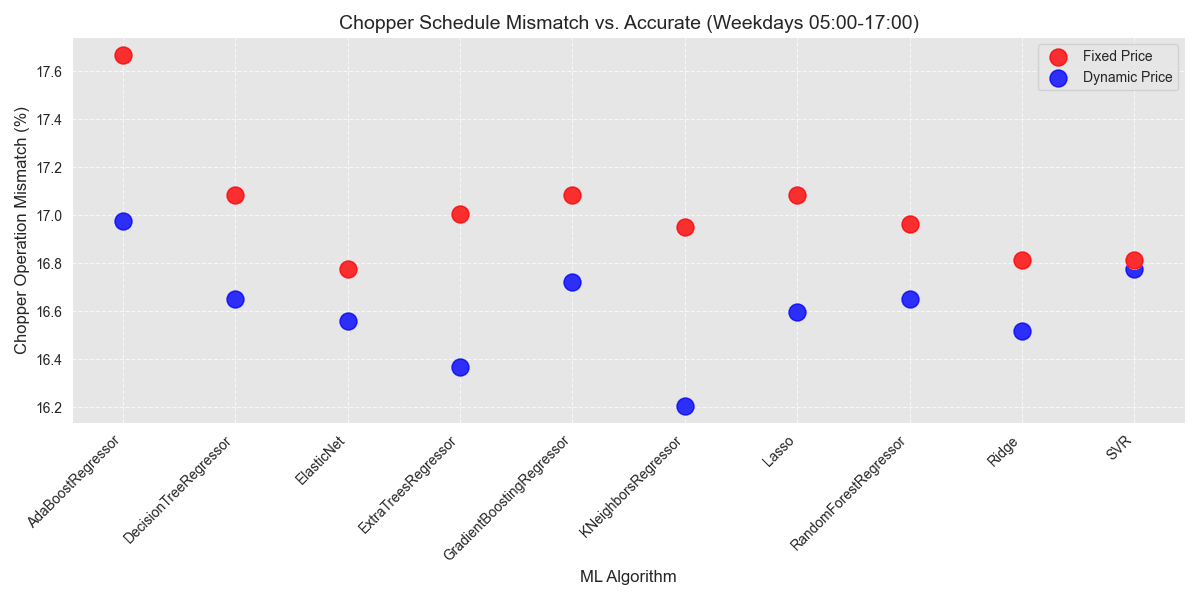}
    \caption{Operational mismatch of MPC chopper schedules for different ML forecasting methods with respect to the perfect-forecast case, showing that cost differences are not driven by the frequency of mismatches but by their timing.}
    \label{fig:percentage_of_mismatch}
\end{figure}

\begin{figure}[H]
    \centering
    \includegraphics[width=1.0\linewidth]{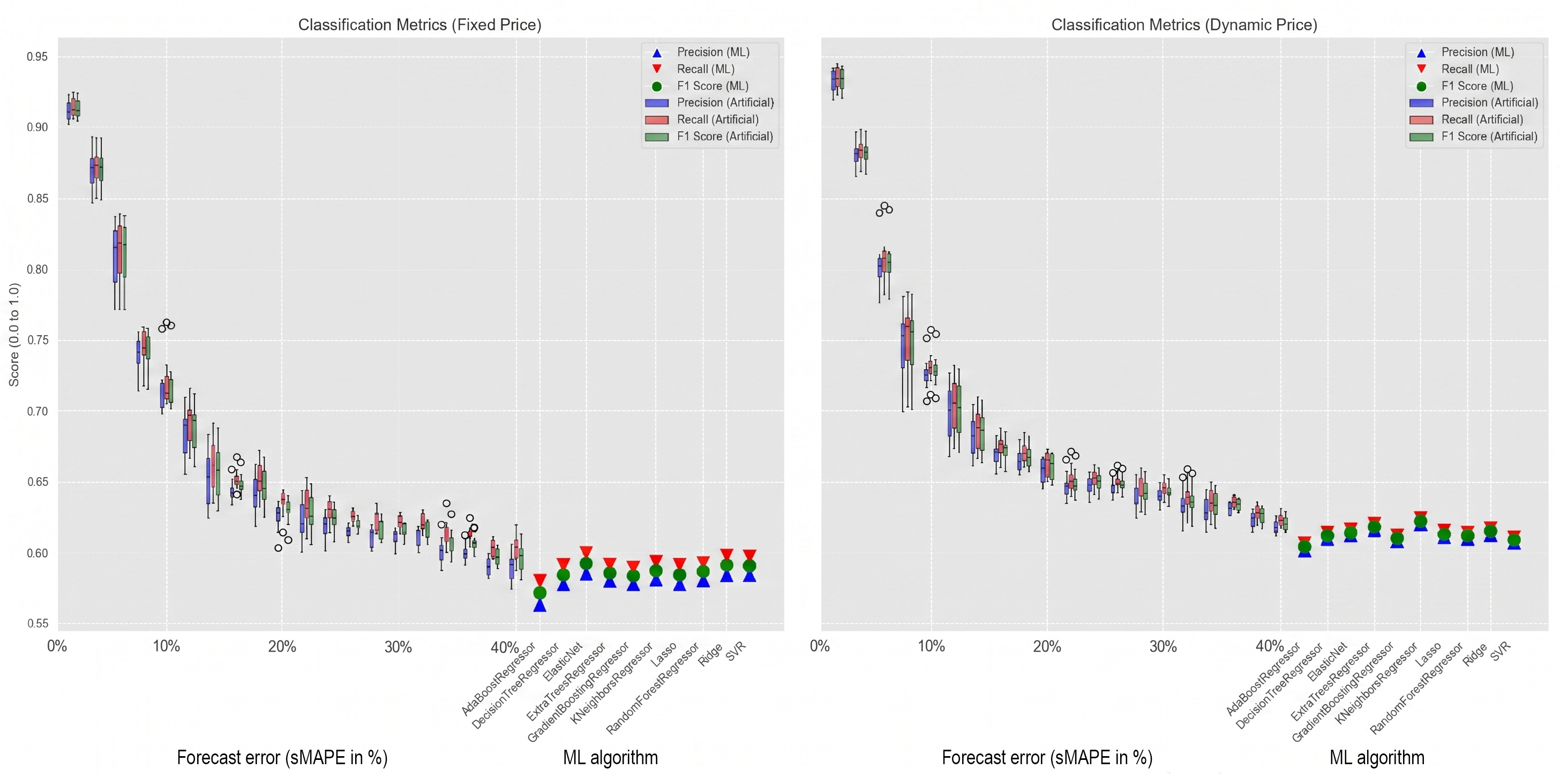}
    \caption{Classification metrics (Precision, Recall, and F1 Score) for predicting binary chopper activations across synthetic forecast and ten machine-learning algorithms under Fixed and Dynamic pricing scenarios.}
    \label{fig:Classification_metrics_with_boxplot}
\end{figure}

Figures~\ref{fig:percentage_of_mismatch} and \ref{fig:Classification_metrics_with_boxplot} provide a detailed analysis of the operational mismatch between the MPC chopper schedules derived from perfect versus erroneous forecasts. Figure~\ref{fig:percentage_of_mismatch} illustrates the raw percentage of differing ON/OFF decisions across the evaluated machine-learning algorithms, which remains within a consistently narrow range. To benchmark this performance against theoretical limits, Figure~\ref{fig:Classification_metrics_with_boxplot} compares the classification metrics of these ML algorithms against synthetic forecasts with systematically increasing error levels, revealing how the ML models align with highly degraded synthetic forecasts.

\begin{figure*}[H]
	\centering
	\includegraphics[width=1.0\linewidth]{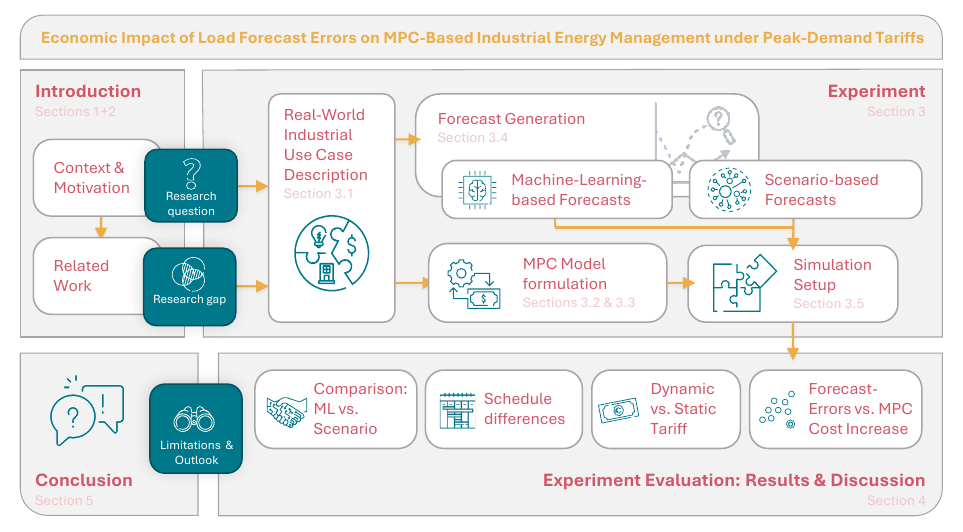}
	\caption{A visual summary of the paper structure}
	\label{fig:paper_structure}
\end{figure*}

\end{document}